\documentclass[11pt]{article}
\usepackage[margin=1in]{geometry}
\usepackage[T1]{fontenc}
\usepackage{lmodern}
\usepackage{amsmath,amssymb,amsthm}
\usepackage{graphicx,booktabs,enumerate}
\usepackage[font=small,labelfont=bf]{caption}
\usepackage[super,sort&compress]{natbib}
\usepackage[hidelinks]{hyperref}
\graphicspath{{./figures/}}
\newcommand{\BF}{\boldsymbol}

\newtheorem{proposition}{Proposition}
\newenvironment{tablenotes}{\par\vspace{3pt}\footnotesize\begin{list}{}{\setlength{\leftmargin}{0pt}\setlength{\labelwidth}{0pt}\setlength{\labelsep}{0pt}\setlength{\itemsep}{0pt}\setlength{\topsep}{0pt}}}{\end{list}}
\newcommand{\bmsection}{\section}
\usepackage{etoolbox,adjustbox}
\AtBeginEnvironment{table}{\small}
\AtBeginEnvironment{table*}{\small}

\begin{document}

\title{Alpha-mixture regression as a generalization of the mixture cure model with a residual hazard}
\author{Zhexuan Yang\thanks{Department of Statistics, The Pennsylvania State University, Pennsylvania, USA. Corresponding author, email: zky5198@psu.edu.}
\and Feng Luan\thanks{School of Mathematical and Statistical Sciences, Northern Illinois University, Illinois, USA.}}
\date{}
\maketitle

\begin{abstract}
Mixture cure models explain a survival curve that becomes flat by a latent group of cured patients whose hazard is zero. For recurrence of estrogen receptor (ER) positive breast cancer this assumption is hard to defend, because relapses continue 10 to 20 years after diagnosis. We propose a Bayesian alpha-mixture regression model for survival data. The population survival function is a power mean of a high-risk and a low-risk component, with a mixing proportion that depends on covariates. The low-risk component keeps a residual hazard of the same event that is estimated from the data. The mixture cure model is a special case. We show that the data determine the hazard ratio over time and the residual hazard in groups where nearly all high-risk patients have the event within follow-up. Covariate effects on the mixing proportion and the size of alpha depend on the assumptions of the model. In simulations the model estimated the hazard ratio at least as well as time-varying effect models, whereas cure models gave a hazard ratio that kept rising when a residual hazard was present. In the METABRIC and Rotterdam cohorts the model explained the reversal of the hazard ratio for ER by early relapse of high-risk ER-negative patients, delayed relapse of high-risk ER-positive patients and a residual hazard in ER-negative patients of about 1.0 and 2.5 per 100 person-years in METABRIC and Rotterdam, respectively. The data did not determine whether ER changes how many patients relapse. The clear answer of the cure models to this question came from their zero-hazard assumption.
\end{abstract}


%% =====================================================================
\section{Introduction}\label{sec:intro}
%% =====================================================================
Patients with estrogen receptor (ER) positive breast cancer can relapse many years after diagnosis. In a meta-analysis of women who had completed five years of endocrine therapy, recurrences continued at a roughly constant rate from year 5 to year 20.\cite{Pan2017} In contrast, most recurrences of ER-negative disease occur in the first few years, and the risk is much lower afterward.\cite{Colleoni2016} The hazard ratio for ER-positive versus ER-negative patients therefore depends on when it is measured. It is below one early in follow-up and above one later, and the two hazard curves cross several years after diagnosis.\cite{Ren2014,Zhang2018} Genomic data tell a similar story. Rueda et al. identified four subgroups of ER-positive tumors with a high risk of late relapse.\cite{Rueda2019} A crossing hazard ratio can arise in two ways. ER status may change how many patients relapse, or it may mainly delay relapse in patients who would have relapsed anyway. The two explanations lead to different predictions for a patient who is still at risk five or ten years after diagnosis, and a single hazard ratio cannot tell them apart. 

Several standard methods can estimate a hazard ratio that changes over time. The Cox model can be fitted within intervals of follow-up, the ER coefficient can be allowed to vary with time, or the log cumulative hazard can be modeled with splines that include time-dependent effects, as in the flexible parametric model of Royston and Parmar.\cite{Royston2002} These methods describe the shape of the hazard ratio, often quite well, but they do not explain where the shape comes from. The hazard ratio can change over time even when the effect of ER on each patient is constant. High-risk patients relapse early, so those still at risk later in follow-up are a selected group, and the selection is not the same among ER-positive and ER-negative patients.\cite{Vaupel1979,Aalen2008} A hazard ratio estimated at ten years therefore compares two groups that are no longer alike, and it is not the effect of ER among otherwise comparable patients.\cite{Hernan2010,Martinussen2020} Survival data alone cannot distinguish this kind of selection from an effect that truly changes over time, so some structural assumption is needed.\cite{Hougaard1995} The question is which assumption is reasonable for these data, and what can still be learned once it is made.

The mixture cure model makes one such assumption, and it matches the two explanations above. It supposes that patients fall into two latent groups, those who will never experience the event, usually called cured, and those who will. Covariates enter through a logistic model for the probability of being uncured and a proportional hazards model for the time to the event among the uncured, so that the effect of a covariate on how many patients relapse and its effect on when they relapse are described by separate parameters.\cite{Farewell1982,Kuk1992,Sy2000,Peng2000} Later work has made both parts more flexible, including spline-based and Bayesian versions.\cite{Wang2012,Gressani2022} Yilmaz et al. applied the model to molecular markers in node-negative breast cancer and found that ER was associated mainly with the timing of distant recurrence, not with the proportion of patients who recurred.\cite{Yilmaz2013} This separation comes at a price because the cured group is assumed to have zero hazard. The assumption is reasonable only when the survival curve becomes flat well before the end of follow-up.\cite{Maller1996} ER-positive breast cancer is the setting where it is hardest to defend. Recurrences continue for at least 20 years, and in METABRIC the Kaplan--Meier curve for ER-positive patients has no clear plateau even after 20 years of follow-up (Section~\ref{sec:app-metabric}). If some patients in the low-risk group do relapse late, a cure model has to attribute those relapses to the uncured group, which distorts the estimated effects on both incidence and timing. Section~\ref{sec:sim} shows that this bias can be large. 

Several extensions relax the zero-hazard assumption, but not in a way that suits recurrence data. In population-based cancer studies, cured patients are allowed to die of other causes at the rate expected in the general population, and this rate is taken from life tables and treated as known.\cite{DeAngelis1999,Lambert2007} Botta et al. multiply the life-table rate by an unknown constant, so that cured patients may have a higher risk of non-cancer death than the general population.\cite{Botta2023} In both cases the hazard of the cured group refers to a different event and is tied to an external life table. For recurrence there is no such table. Patients in the cured group may still relapse, so their hazard concerns the same event as in the uncured group, and its level has to be estimated from the same data. A second line of work uses finite mixtures of proportional hazards regression, in which the mixing proportion depends on covariates and every class has a positive hazard.\cite{McLachlan1994} The classes are either observed causes of failure\cite{Ng2003} or latent groups whose baseline hazards are assumed to be proportional.\cite{Rosen1999,Fei2024} These models have not been linked to the cure model, and they fix the way the proportion of high-risk patients among those still at risk changes over time. Ng and McLachlan also note that the logistic and the component coefficients are hard to separate unless follow-up is long.\cite{Ng2003} Finally, the $\alpha$-mixture of Asadi et al. combines survival functions through a power mean, in which a single parameter $\alpha$ controls how the weights of the components change over time.\cite{Asadi2019} Its probabilistic properties have been studied in detail,\cite{Shojaee2021,Barmalzan2021} and Bayesian estimation without covariates was developed recently,\cite{Luan2026} but no regression version of the model exists. 

In this paper we propose an $\alpha$-mixture regression model for survival data, in which the low-risk group keeps a residual hazard of the same event that is estimated from the data. The model contains the cure model as a special case and extends the $\alpha$-mixture of Asadi et al.\cite{Asadi2019} and the Bayesian estimation of Luan et al.\cite{Luan2026} to the regression setting. We also show which parts of the split into high-risk and low-risk components the data can determine. In two breast cancer cohorts the delay of relapse in ER-positive patients and the residual hazard of ER-negative patients are well determined, while the effect of ER on how many patients relapse is not. The clear answer that the cure model gives to this last question comes from its assumption of a zero hazard in the cured group. The rest of the paper is organized as follows. Section~\ref{sec:methods} introduces the model and its special cases, defines the derived quantities that describe how the group of patients still at risk changes during follow-up, discusses which quantities are identified by the data and which depend on modeling assumptions, and describes Bayesian inference. Section~\ref{sec:sim} compares the model with cure models and time-varying effect models in a simulation study. Section~\ref{sec:application} applies the model to recurrence data from METABRIC and the Rotterdam tumor bank, and Section~\ref{sec:discussion} concludes with a discussion.

%% =====================================================================
\section{Methods}\label{sec:methods}
%% =====================================================================

\subsection{The $\alpha$-mixture regression model}\label{sec:model}

Let $T_i$ denote the time from diagnosis to the event of interest for patient $i = 1, \dots, n$, and let $\BF z_i$ be a $q$-dimensional vector of baseline covariates. The event time is subject to right censoring at time $C_i$, so that we observe $Y_i = \min(T_i, C_i)$ and the event indicator $\delta_i = I(T_i \le C_i)$. We assume that $C_i$ is independent of $T_i$ given $\BF z_i$ and that the censoring distribution does not involve the model parameters. For a generic patient with event time $T$ and covariate vector $\BF z$, we write $S(t \mid \BF z) = \Pr(T > t \mid \BF z)$ for the survival function and $h(t \mid \BF z)$ for the hazard function.

The model describes the population through two components. Component~1 contains patients at high risk of the event and component~2 contains patients at low risk. Unlike in a cure model, patients in component~2 can still experience the event, and they keep a residual hazard of the same event. The mixing proportion $p(\BF z)$ of the high-risk component depends on the covariates through a logistic model,
\begin{equation}\label{eq:p}
p(\BF z) = \operatorname{logit}^{-1}(\gamma_0 + \BF\gamma^\top \BF z),
\end{equation}
where $\gamma_0$ is an intercept and $\BF\gamma$ is a $q$-dimensional vector of regression coefficients. The mixing proportion gives the proportion of high-risk patients among those with covariates $\BF z$ at the start of follow-up (Section~\ref{sec:w1}). Within component $j \in \{1, 2\}$, the covariates act through proportional hazards,
\begin{equation}\label{eq:components}
h_j(t \mid \BF z) = h_{0j}(t)\, e^{\BF\beta_j^\top \BF z}, \qquad
S_j(t \mid \BF z) = \exp\{-H_{0j}(t)\, e^{\BF\beta_j^\top \BF z}\},
\end{equation}
where $\BF\beta_j$ is a $q$-dimensional vector of regression coefficients, $h_{0j}$ is the baseline hazard of component $j$ and $H_{0j}(t) = \int_0^t h_{0j}(u)\,\mathrm{d}u$ is its cumulative hazard. The model thus has three sets of regression coefficients. The coefficients $\BF\gamma$ describe how the covariates change the proportion of high-risk patients at the start of follow-up, and $\BF\beta_1$ and $\BF\beta_2$ describe how they change the hazard within the high-risk and the low-risk component. For simplicity of notation the same vector $\BF z$ enters all three parts, but a covariate can be removed from any part by fixing its coefficient at zero.

Following Asadi et al.,\cite{Asadi2019} the two components are combined through their $\alpha$-mixture,
\begin{equation}\label{eq:alphamix}
S(t \mid \BF z) = \big[p(\BF z)\, S_1(t \mid \BF z)^{\alpha} + \{1 - p(\BF z)\}\, S_2(t \mid \BF z)^{\alpha}\big]^{1/\alpha}, \qquad \alpha \neq 0,
\end{equation}
where the mixing power $\alpha$ can be any real number, and for $\alpha = 0$ the survival function is defined by the limit $S(t \mid \BF z) = S_1(t \mid \BF z)^{p(\BF z)}\, S_2(t \mid \BF z)^{1 - p(\BF z)}$. Equation~\eqref{eq:alphamix} is the weighted power mean of $S_1$ and $S_2$ with weights $p(\BF z)$ and $1 - p(\BF z)$. It is the usual arithmetic mixture when $\alpha = 1$, the geometric mixture when $\alpha = 0$ and the harmonic mixture when $\alpha = -1$. For every $\alpha$, $S(t \mid \BF z)$ is a valid survival function that lies between $S_1(t \mid \BF z)$ and $S_2(t \mid \BF z)$, because a weighted power mean is increasing in each of its arguments and lies between the smallest and the largest of them. When $\alpha = 1$ the two components can be read as latent classes of patients and $p(\BF z)$ as the probability of belonging to the high-risk class (Section~\ref{sec:special}). For other values of $\alpha$ this reading is no longer exact, and $\alpha$ determines how the proportion of high-risk patients among those still at risk, that is, among those who have not yet had the event, changes during follow-up (Section~\ref{sec:w1}). We nevertheless refer to the two components as the high-risk and the low-risk component throughout.

We model each baseline hazard $h_{0j}$ in \eqref{eq:components} as a cubic B-spline with positive coefficients,
\begin{equation}\label{eq:baseline}
h_{0j}(t) = \sum_{m=1}^{K_j} a_{jm} B_{jm}(t), \qquad
H_{0j}(t) = \sum_{m=1}^{K_j} a_{jm} I_{jm}(t), \qquad a_{jm} > 0,
\end{equation}
where $B_{j1}, \dots, B_{jK_j}$ is a cubic B-spline basis and $I_{jm}(t) = \int_0^t B_{jm}(u)\,\mathrm{d}u$. Since B-splines are nonnegative, positive coefficients give a positive hazard, and the cumulative hazard is available in closed form. Up to a rescaling of the coefficients this is the M-spline baseline with positive coefficients, whose integrated basis is the I-spline basis. The interior knots are placed at quantiles of the observed event times, and the boundary knots are $0$ and the largest observed time $\tau = \max_i Y_i$. The numbers of knots are given in Section~\ref{sec:inference}.

Exchanging the two components, together with $p(\BF z)$ and $1 - p(\BF z)$, leaves the likelihood unchanged. To remove this label switching we require $h_{01}(t) \ge h_{02}(t)$ for all $t \in [0, \tau]$. The constraint applies to the baseline hazards, that is, to patients with $\BF z = \BF 0$. Because the covariates may act differently in the two components ($\BF\beta_1 \neq \BF\beta_2$), the hazard of component~1 need not be the larger one for every patient, and the names high-risk and low-risk refer to the baseline.

\subsection{Special cases}\label{sec:special}

Several familiar models are special or limiting cases of the $\alpha$-mixture regression model. They show which features of the data each parameter is meant to capture, and they make clear what is gained when $\alpha$ is estimated rather than fixed.

\begin{proposition}\label{prop:nesting}
Consider the model defined by \eqref{eq:p}, \eqref{eq:components} and \eqref{eq:alphamix}.
\begin{enumerate}[(i)]
\item If $\alpha = 1$, then $S(t \mid \BF z) = p(\BF z)\, S_1(t \mid \BF z) + \{1 - p(\BF z)\}\, S_2(t \mid \BF z)$, which is a two-class mixture of proportional hazards regressions with a logistic mixing proportion.
\item If $\alpha = 1$ and $h_{02}(t) \to 0$ for all $t \in [0, \tau]$, then $S(t \mid \BF z) \to p(\BF z)\, S_1(t \mid \BF z) + 1 - p(\BF z)$ for all $t \in [0, \tau]$, which is the mixture cure model with incidence $p(\BF z)$ and latency $S_1(t \mid \BF z)$.
\item If $\alpha = 0$, the population hazard is $h(t \mid \BF z) = p(\BF z)\, h_1(t \mid \BF z) + \{1 - p(\BF z)\}\, h_2(t \mid \BF z)$, a mixture of the component hazards whose weights do not change over time.
\item If $\alpha = 0$, $\BF\gamma = \BF 0$ and $\BF\beta_1 = \BF\beta_2 = \BF\beta$, then $h(t \mid \BF z) = h_0(t)\, e^{\BF\beta^\top \BF z}$ with $h_0(t) = p\, h_{01}(t) + (1 - p)\, h_{02}(t)$ and $p = \operatorname{logit}^{-1}(\gamma_0)$, which is the Cox proportional hazards model with a spline baseline hazard.
\end{enumerate}
\end{proposition}

The proof is given in Appendix~\ref{app:proof}.

Part~(i) shows that $\alpha = 1$ gives the usual latent class interpretation. The two components are subgroups of patients and $p(\BF z)$ is the probability of belonging to the high-risk subgroup. Because high-risk patients tend to have the event earlier, those still at risk are increasingly likely to belong to the low-risk subgroup as follow-up proceeds, as long as the hazard of the high-risk subgroup is the larger one (Section~\ref{sec:w1}). Mixtures of this form, with covariates in the mixing proportion and in the component hazards, have been used for competing risks and for heterogeneous survival data.\cite{McLachlan1994,Ng2003,Fei2024}

Part~(ii) connects the model to the cure model.\cite{Farewell1982,Kuk1992,Sy2000} Because the spline coefficients in \eqref{eq:baseline} are positive, $h_{02}$ cannot be exactly zero, so the cure model is a limiting case rather than a point of the parameter space. In practice this makes little difference, since the coefficients can be arbitrarily small and the fitted residual hazard then becomes negligible. When the data contain a cured group, the model can therefore approximate the cure model closely, while it can also estimate a positive residual hazard when the cure assumption fails.

Parts~(iii) and (iv) describe the other end of the range. For $\alpha = 0$ the proportion of high-risk patients among those still at risk does not change during follow-up, so the model contains no selection. The covariates then enter the population hazard only through the products $p(\BF z)\, e^{\BF\beta_1^\top \BF z}$ and $\{1 - p(\BF z)\}\, e^{\BF\beta_2^\top \BF z}$, and a change in the mixing proportion can be offset by a change in the component hazards. The effect of a covariate on the mixing proportion is therefore separated from its effect within the components only when $\alpha \neq 0$, a point we return to in Section~\ref{sec:ident}. Part~(iv) shows that the Cox model is nested as well, so the model reduces to proportional hazards when there is no selection and the covariates act in the same way on both components and not at all on the mixing proportion.

\subsection{Population hazard and derived quantities}\label{sec:w1}

Let $H_j(t \mid \BF z) = H_{0j}(t)\, e^{\BF\beta_j^\top \BF z}$ denote the cumulative hazard of component $j$. Differentiating $-\log S(t \mid \BF z)$ in \eqref{eq:alphamix} with respect to $t$ shows that the population hazard is a weighted average of the two component hazards,
\begin{equation}\label{eq:hazard}
h(t \mid \BF z) = w_1(t \mid \BF z)\, h_1(t \mid \BF z) + \{1 - w_1(t \mid \BF z)\}\, h_2(t \mid \BF z),
\end{equation}
with weight
\begin{equation}\label{eq:w1}
w_1(t \mid \BF z) = \frac{p(\BF z)\, S_1(t \mid \BF z)^{\alpha}}{p(\BF z)\, S_1(t \mid \BF z)^{\alpha} + \{1 - p(\BF z)\}\, S_2(t \mid \BF z)^{\alpha}}.
\end{equation}
This is the failure rate representation of the $\alpha$-mixture given by Asadi et al.,\cite{Asadi2019} written here with covariates. The weight $w_1(t \mid \BF z)$ is the proportion of high-risk patients among those still at risk at time $t$. It starts from $w_1(0 \mid \BF z) = p(\BF z)$ for every $\alpha$, so $p(\BF z)$ is this proportion at the start of follow-up and $\BF\gamma$ describes how the covariates change it. When $\alpha = 1$, $w_1(t \mid \BF z)$ is the probability that a patient still at risk at time $t$ belongs to the high-risk component.

To interpret $\alpha$ and $\BF\gamma$, it helps to write the weight on the logit scale. Dividing \eqref{eq:w1} by $1 - w_1(t \mid \BF z)$ and using $S_j(t \mid \BF z) = \exp\{-H_j(t \mid \BF z)\}$ gives
\begin{equation*}
\frac{w_1(t \mid \BF z)}{1 - w_1(t \mid \BF z)} = \frac{p(\BF z)}{1 - p(\BF z)} \exp[-\alpha \{H_1(t \mid \BF z) - H_2(t \mid \BF z)\}],
\end{equation*}
so that
\begin{equation}\label{eq:logitw1}
\operatorname{logit} w_1(t \mid \BF z) = \gamma_0 + \BF\gamma^\top \BF z - \alpha \{H_1(t \mid \BF z) - H_2(t \mid \BF z)\}.
\end{equation}
At $t = 0$ both cumulative hazards are zero, and the log odds are given by the logistic model \eqref{eq:p}. After that, the log odds change by $-\alpha$ times the difference between the cumulative hazards of the two components. Because the high-risk component usually accumulates hazard faster, this difference grows over time. With $\alpha = 1$ the patients still at risk lose their high-risk members at the rate implied by a latent class model. A larger $\alpha$ makes this loss faster and a value between $0$ and $1$ makes it slower. With $\alpha = 0$ the proportion stays at $p(\BF z)$ throughout follow-up, and with $\alpha < 0$ it increases over time. The mixing power $\alpha$ therefore controls the speed and the direction of this selection. Note also that $\BF\gamma$ describes the proportion of high-risk patients only at the start of follow-up. At later times this proportion depends on $\BF\beta_1$ and $\BF\beta_2$ as well, through the cumulative hazards.

\label{sec:derived}%
Equations \eqref{eq:hazard} and \eqref{eq:w1} lead to several quantities that we report in addition to the regression coefficients. The first is the hazard ratio between two covariate vectors $\BF z_1$ and $\BF z_0$,
\begin{equation}\label{eq:hr}
\mathrm{HR}(t) = \frac{h(t \mid \BF z_1)}{h(t \mid \BF z_0)}.
\end{equation}
Since the weights change over time, $\mathrm{HR}(t)$ changes over time even though the covariates act through proportional hazards within each component. Unlike in a Cox model, the hazard ratio for a contrast in one covariate also depends on the values of the other covariates, because these affect the proportion of high-risk patients among those still at risk. We therefore report $\mathrm{HR}(t)$ for specified reference profiles.

The remaining quantities are the terms on the right-hand side of \eqref{eq:hazard}. They are the component hazards $h_1(t \mid \BF z)$ and $h_2(t \mid \BF z)$, the weight $w_1(t \mid \BF z)$, and the share of the population hazard that comes from the low-risk component,
\begin{equation}\label{eq:pi2}
\pi_2(t \mid \BF z) = \frac{\{1 - w_1(t \mid \BF z)\}\, h_2(t \mid \BF z)}{h(t \mid \BF z)}.
\end{equation}
The hazard $h_2(t \mid \BF z)$ is the residual hazard that a cure model sets to zero, and $\pi_2(t \mid \BF z)$ is the proportion of the events at time $t$ that occur in low-risk patients. It answers a question of clinical interest, namely whether late events are mainly events in the remaining high-risk patients or events in low-risk patients. In a cure model $\pi_2$ is zero by assumption. The proportion $w_1$ alone does not answer this question, because $h_1$ is usually much larger than $h_2$, so that even a small proportion of high-risk patients can account for a substantial share of the events. Which of these quantities are determined by the data, and which rely on the model, is discussed in Section~\ref{sec:ident}.

\subsection{Identification}\label{sec:ident}

The model separates the population hazard into components, but survival data alone cannot always tell how this separation should be made.\cite{Hougaard1995} This subsection describes which quantities are determined by the data and which rely on the structure of the model, so that results can be reported accordingly.

The likelihood of the observed data is
\begin{equation}\label{eq:lik}
L = \prod_{i=1}^{n} h(Y_i \mid \BF z_i)^{\delta_i}\, S(Y_i \mid \BF z_i).
\end{equation}
It depends on the parameters only through the population survival functions $S(t \mid \BF z)$ for $t \in [0, \tau]$ and the covariate vectors in the data, so any two parameter values that give the same population survival functions on $[0, \tau]$ have the same likelihood. The population hazard $h(t \mid \BF z)$ and the hazard ratio \eqref{eq:hr} are functions of these survival functions. They are therefore determined by the data within the range of follow-up, apart from sampling variability. The decomposition \eqref{eq:hazard} is a different matter. The same population hazard can be written as a weighted average of two component hazards in many ways, and the data favor one of them only through the restrictions that the model imposes.

The data can separate the two components most clearly when nearly all high-risk patients have had the event before the end of follow-up, so that $w_1(t \mid \BF z)$ is close to zero at late times. By \eqref{eq:hazard}, the population hazard then equals $h_2(t \mid \BF z)$ at late times, and the residual hazard is determined by the late part of the data. In the Kaplan--Meier curve this shows as a late part that declines only slowly at the rate of the residual hazard and is completely flat when the residual hazard is zero. The cure model relies on the same feature, and its estimate of the cure fraction is reliable only when follow-up is long enough for the survival curve to become flat.\cite{Maller1996}

When many high-risk patients are still at risk at the end of follow-up, the late hazard is the sum of two terms of similar size, and the data determine the sum rather than each term. The cure model already has this problem. Its survival function $1 - p\,F_1(t)$ depends on the probability $p$ of being uncured and on the distribution function $F_1$ of the time to the event among the uncured only through the product $p\,F_1(t)$. Suppose that the uncured patients have not all had the event by the end of follow-up. Then $F_1(\tau) < 1$, and the product stays the same on $[0, \tau]$ when $p$ is replaced by $c\,p$ and $F_1$ by $F_1/c$ for any $c$ between $F_1(\tau)$ and $1/p$. Unless the survival curve becomes flat before the end of follow-up, $p$ is therefore not identified.\cite{Hanin2014} In our model a late event can, in addition, be attributed either to high-risk patients who remain at risk or to the residual hazard of the low-risk component.

Covariates change the picture because the components share their baseline hazards across covariate values. Suppose that a binary covariate $z$ defines two groups, that nearly all high-risk patients in the group with $z = 0$ have the event within follow-up but many in the group with $z = 1$ do not, and that the same covariate enters all three parts of the model. The data from the group with $z = 0$ determine the baseline residual hazard $h_{02}$ at late times. In the group with $z = 1$ the population hazard is given by \eqref{eq:hazard} with component hazards $h_{01}(t)\, e^{\beta_1}$ and $h_{02}(t)\, e^{\beta_2}$, and the proportion $w_1(t \mid 1)$ depends on $\gamma$, $\beta_1$, $\beta_2$ and $\alpha$ through \eqref{eq:logitw1}. Because $\beta_2$ is free, the residual hazard in this group can take any level. A higher residual hazard combined with fewer high-risk patients, that is, a smaller $\gamma$, then fits the data about as well as a lower residual hazard combined with more high-risk patients. The effect of the covariate on the mixing proportion is therefore only weakly identified, and its posterior distribution depends on the prior and on modeling choices. This agrees with the remark of Ng and McLachlan that the coefficients of the logistic part and of the components of a mixture regression are hard to separate unless follow-up is long.\cite{Ng2003}

Further restrictions can make such a quantity identified. For example, if $\beta_2 = 0$, the covariate does not change the hazard of the low-risk component, so low-risk patients with $z = 0$ and with $z = 1$ have the same residual hazard $h_{02}(t)$. The proportion of high-risk patients in the group with $z = 1$ then follows from \eqref{eq:hazard}. The information gained in this way comes from the restriction and not from the data, and a restricted model may fit the data as well as the unrestricted one. We therefore treat such restrictions as sensitivity analyses rather than as part of the main model (Section~\ref{sec:app-metabric}). The cure model obtains its effects on the mixing proportion in the same way, from the restriction $h_2 \equiv 0$. Unlike $\beta_2 = 0$, this restriction can be checked against the data, and in our applications it fits worse (Section~\ref{sec:app-metabric}).

The data determine the sign of $\alpha$, which decides whether the proportion of high-risk patients among those still at risk decreases or increases over time. Its size is determined only weakly. For large positive $\alpha$ the $\alpha$-mixture approaches the larger of $S_1$ and $S_2$,\cite{Asadi2019} so a further increase in $\alpha$ changes the survival curve very little. The likelihood then becomes flat in $\alpha$, and its posterior follows the prior (Section~\ref{sec:sim}). Because $\alpha$ and $\gamma_0$ can partly compensate for each other in \eqref{eq:logitw1}, the level of $p(\BF z)$ is also weakly identified when $\alpha$ is estimated, whereas differences between covariate groups are better determined.

These results decide how we report the fitted model. The hazard ratio $\mathrm{HR}(t)$ and the population hazards are determined by the data, and we treat them as the main results. The residual hazard $h_2(t \mid \BF z)$ and the proportion $\pi_2(t \mid \BF z)$ are reported only for covariate groups in which nearly all high-risk patients have the event within follow-up. Whether a group meets this condition can be checked in two ways. The estimated $w_1(t \mid \BF z)$ should be close to zero at late times, and the late part of the Kaplan--Meier curve should decline only slowly. The remaining quantities depend partly on the prior and on the restrictions of the model. These are the coefficients $\BF\gamma$, the level of $p(\BF z)$, the size of $\alpha$, and the decomposition in groups where many high-risk patients are still at risk at the end of follow-up. We report them together with their sensitivity to the prior and to restrictions such as $\beta_2 = 0$.

We also run several chains from different starting values of $\alpha$. If the chains settle on decompositions in which $\BF\gamma$ has opposite signs, the data do not support a single decomposition. In our simulations this happened mainly when the population did not consist of two latent classes, but it can also be caused by weak identification. Agreement between chains, however, does not show by itself that the decomposition is supported by the data.

\subsection{Bayesian inference}\label{sec:inference}

We fit the model by Markov chain Monte Carlo, with the likelihood \eqref{eq:lik} and the prior distributions described below. Before fitting, time is divided by the median observed time $s$, so that the baseline hazards and the priors on their coefficients refer to a common scale across data sets. All hazards are transformed back to the original time scale for reporting.

The interior knots of the baseline hazards are placed as described in Section~\ref{sec:model}. We use three interior knots for the high-risk component and one for the low-risk component, so that $K_1 = 7$ and $K_2 = 5$. The low-risk component has fewer knots because its hazard is informed mainly by late follow-up, when few events remain. The spline coefficients are parameterized on the log scale, and smoothness is encouraged by a first-order random walk prior,
\begin{equation}\label{eq:rwprior}
\log a_{j1} \sim N(\mu_j, \sigma_j^2), \qquad \log a_{jm} - \log a_{j,m-1} \sim N(0, \tau_j^2), \quad m = 2, \dots, K_j,
\end{equation}
with $(\mu_1, \sigma_1) = (0, 2)$ and $(\mu_2, \sigma_2) = (-2, 1.5)$ on the standardized time scale. The smoothing parameters are fixed at $\tau_1 = 1$ and $\tau_2 = 0.3$, so that the residual hazard is smoother than the hazard of the high-risk component. Together with the knots, the random walk prior determines how flexible the baseline hazards are. The constraint $h_{01}(t) \ge h_{02}(t)$ of Section~\ref{sec:model} is checked on an equally spaced grid of 60 time points in $[0, \tau]$, and parameter values that violate it on the grid have prior probability zero.

The regression coefficients have independent normal priors, $\gamma_0 \sim N(0, 1.5^2)$ and $N(0, 1)$ for each element of $\BF\gamma$, $\BF\beta_1$ and $\BF\beta_2$. For $\alpha$ we use $N(0.5, 1.5^2)$. This prior is centered between $\alpha = 0$, which means no selection, and $\alpha = 1$, which corresponds to latent classes, and favors neither. It places 95\% of its mass on $(-2.4, 3.4)$, which covers both directions of selection. A much wider prior is not harmless here. Since the likelihood is flat for large $\alpha$ (Section~\ref{sec:ident}), a wide prior lets the posterior drift toward large values that the data do not support. We examine the sensitivity of the results to this choice in Section~\ref{sec:app-metabric}.

The posterior is explored with an adaptive random walk Metropolis-within-Gibbs algorithm, which is described in Appendix~\ref{app:sampler}. In the applications we run four chains started from $\alpha = -1, 0, 1$ and $2$, each with 10,000 burn-in iterations followed by 10,000 retained iterations. The simulation study uses two chains of 2,000 burn-in and 2,000 retained iterations, started from $\alpha = 0$ and $1$ (Section~\ref{sec:sim}). Starting values that differ in $\alpha$ make it more likely that chains settle on different decompositions when the data support more than one (Section~\ref{sec:ident}). Convergence diagnostics are reported in the Supplementary Material.

Models are compared by the log pseudo-marginal likelihood (LPML), the sum over patients of the logarithm of the conditional predictive ordinate,\cite{Geisser1979,Gelfand1994} which we estimate from the retained draws by the harmonic mean of the likelihood contributions. All derived quantities of Section~\ref{sec:w1} are computed for each of a thinned set of retained draws (in the applications 1,000 for the hazard ratio and 1,500 for the decomposition into components) on a grid of time points and then summarized by the posterior median and the 2.5\% and 97.5\% posterior quantiles. The posterior median of a derived quantity is therefore not the quantity evaluated at the posterior medians of the parameters. R code to fit the model and reproduce all analyses is available at \url{https://github.com/zyang1919/alpmixreg}.

%% =====================================================================
\section{Simulation study}\label{sec:sim}
%% =====================================================================

\subsection{Design}\label{sec:sim-design}

The simulation study examines how well the model recovers the hazard ratio over time and its decomposition, and how it compares with cure models and with models in which the effect of the covariate changes over time. We use three such time-varying effect models. These are a Cox model with a piecewise constant effect, a Cox model with a $\log t$ effect, and the Royston--Parmar model. They describe the hazard ratio directly and do not split it into components. We consider six scenarios, each with a specific purpose (Table~\ref{tab:scenarios}).

All scenarios have $n = 1000$ patients and a single binary covariate $z \sim \mathrm{Bernoulli}(0.5)$. Censoring times are uniform on $(0, 40)$ years and truncated at 20 years, so that follow-up lasts at most 20 years. Each scenario is replicated 100 times.

In Scenarios 1, 2, 3 and 6, the data are generated from two latent classes. A patient belongs to the high-risk class with probability $\operatorname{logit}^{-1}(\gamma_0 + \gamma z)$, with $\gamma_0 = \operatorname{logit}(0.4)$. In the high-risk class the time to the event has a Weibull hazard $h_{01}(t)$ with shape 1.5 and scale 2 years, multiplied by $e^{\beta_1 z}$. In addition, every patient is exposed to a constant residual hazard $h_0$ that does not depend on $z$. A patient in the low-risk class therefore has hazard $h_0$, and a patient in the high-risk class has hazard $h_{01}(t)\, e^{\beta_1 z} + h_0$. These scenarios are close to, but not exactly of, the form \eqref{eq:components}.

In Scenarios 4 and 5, the event times are drawn directly from the $\alpha$-mixture \eqref{eq:alphamix}, with the same high-risk component as above, a low-risk component with constant hazard $h_0$, and $\alpha = 3$ or $\alpha = -1$. These two scenarios follow our model exactly.

Scenario 6 differs from Scenario 2 only in the baseline hazard of the high-risk class, which has a log-normal shape with median 2 years and log-scale standard deviation 0.6. This hazard first rises and then falls, unlike the Weibull hazard.

\begin{table*}%
\caption{Simulation scenarios. In all scenarios $\gamma_0 = \operatorname{logit}(0.4)$, and the high-risk class has a Weibull hazard with shape 1.5 and scale 2 years, except in Scenario 6, where it has a log-normal shape.\label{tab:scenarios}}
\begin{adjustbox}{max width=\textwidth,max totalheight=0.85\textheight,center}
\begin{tabular}{@{}lllrrrrl@{}}\toprule
\textbf{Scenario} & \textbf{Purpose} & \textbf{Generation} & $\gamma$ & $\beta_1$ & $h_0$ & $\alpha$ & \textbf{Section} \\
\midrule
1 & Cost of a residual hazard & latent classes   & 0   & $-1.65$ & 0    & 1    & \ref{sec:sim-cure} \\
2 & Cure models under a residual hazard & latent classes   & 0   & $-1.65$ & 0.02 & 1    & \ref{sec:sim-residual} \\
3 & Residual hazard, $z$ affecting both $p$ and $h_1$ & latent classes  & 0.5 & $-1$    & 0.02 & 1    & \ref{sec:sim-residual} \\
4 & Fixing $\alpha = 1$ when $\alpha > 1$ & $\alpha$-mixture & 0.5 & $-1$    & 0.02 & 3    & \ref{sec:sim-alpha} \\
5 & Fixing $\alpha = 1$ when $\alpha < 0$ & $\alpha$-mixture & 0.5 & $-1$    & 0.02 & $-1$ & \ref{sec:sim-alpha} \\
6 & Robustness to baseline shape & latent classes   & 0   & $-1.65$ & 0.02 & 1    & \ref{sec:sim-baseline} \\
\bottomrule
\end{tabular}
\end{adjustbox}
\begin{tablenotes}
\item[] $h_0$ is the residual hazard per year. A seventh scenario without latent classes, with $\log \mathrm{HR}(t) = -1 + 0.2t$, is reported in the Supplementary Material.
\end{tablenotes}
\end{table*}

We compare seven methods. Three are versions of the model of Section~\ref{sec:methods}, fitted as in Section~\ref{sec:inference} with two chains started from $\alpha = 0$ and $\alpha = 1$. Model~A is the Bayesian cure model, with $\alpha = 1$ and $h_{02} \equiv 0$. Model~B fixes $\alpha = 1$, and model~C estimates $\alpha$.

The other four methods are the semiparametric cure model fitted with smcure, a Cox model with a piecewise constant effect of $z$ on the intervals 0 to 2, 2 to 5, 5 to 8, 8 to 12 and more than 12 years, a Cox model with the time-varying effect $\theta_0 + \theta_1 \log t$, and a Royston--Parmar model\cite{Royston2002} with four degrees of freedom for the baseline and three for the time-varying effect of $z$. For smcure, which gives no hazard ratio directly, we compute $\mathrm{HR}(t)$ from the fitted survival curves as the ratio of the cumulative hazard increments over $(t - 0.5, t + 0.5)$. No intervals are available for smcure.

The main criterion is the accuracy of the estimated $\log \mathrm{HR}(t)$ on the grid $t_k = 0.25, 0.50, \dots, t_{\max}$ years, $k = 1, \dots, K$. Let $e_{rk}$ denote the error of the estimate of $\log \mathrm{HR}(t_k)$ in replicate $r$, where the Bayesian estimate is the posterior median. We report the integrated absolute bias and the root integrated mean squared error,
\begin{equation*}
\mathrm{IAB} = \frac{1}{K} \sum_{k=1}^{K} \Big| \frac{1}{100} \sum_{r=1}^{100} e_{rk} \Big|, \qquad
\mathrm{IRMSE} = \Big( \frac{1}{K} \sum_{k=1}^{K} \frac{1}{100} \sum_{r=1}^{100} e_{rk}^2 \Big)^{1/2},
\end{equation*}
together with the coverage of the 95\% intervals, averaged over the grid. We use $t_{\max} = 15$ years except in two scenarios. Few patients remain at risk near the end of follow-up at 20 years, and the estimates there would mainly reflect sampling variability. In Scenario~1 the true hazard ratio computed from the generating model exceeds 100 after 8 years, so $t_{\max} = 8$. In Scenario~5 almost all patients with $z = 0$ have had the event by year 6, so $t_{\max} = 5$. With a single covariate, $\gamma$ is the log odds ratio of the mixing proportion for $z = 1$ against $z = 0$, and $\beta_1$ is the log hazard ratio within the high-risk class. For these two parameters we report the bias of the posterior median and the coverage and width of the 95\% credible intervals.

Each of the following subsections reports the results for its own scenarios in a separate table. A table with the hazard ratio criteria for all scenarios side by side is given in the Supplementary Material.

\subsection{True cure}\label{sec:sim-cure}

\begin{table*}%
\caption{Results for Scenario~1 (true cure; 100 replicates). In this scenario the cure model (A) is the correct model, and the comparison of interest is between model~C and model~A. IRMSE and coverage refer to $\log \mathrm{HR}(t)$ on the grid from 0.25 to 8 years. For $\gamma$ (true value 0) and $\beta_1$ (true value $-1.65$) the table gives the bias of the posterior median and the coverage and mean width of the 95\% credible interval. For the residual hazard $h_2$ at 10 years (true value 0) it gives the average posterior median.\label{tab:sim1}}
\begin{adjustbox}{max width=\textwidth,max totalheight=0.85\textheight,center}
\begin{tabular}{@{}lrrrrrrrrr@{}}\toprule
 & \multicolumn{2}{c}{$\log \mathrm{HR}(t)$} & \multicolumn{3}{c}{$\gamma$} & \multicolumn{3}{c}{$\beta_1$} & \multicolumn{1}{c}{$h_2$ at 10 years} \\
\cmidrule{2-3}\cmidrule{4-6}\cmidrule{7-9}\cmidrule{10-10}
\textbf{Method} & \textbf{IRMSE} & \textbf{Coverage} & \textbf{Bias} & \textbf{Coverage} & \textbf{Width} & \textbf{Bias} & \textbf{Coverage} & \textbf{Width} & \textbf{Estimate} \\
\midrule
C       & 0.40 & 0.92 & 0.01 & 0.94 & 0.94 & 0.06    & 0.98 & 0.64 & 0.0005 \\
B       & 0.41 & 0.92 & 0.00 & 0.95 & 0.78 & $-0.01$ & 0.99 & 0.62 & 0.0005 \\
A       & 0.40 & 0.94 & 0.04 & 0.92 & 0.73 & $-0.01$ & 0.97 & 0.60 & 0 \\
smcure  & 0.46 & --   & 0.00 & --   & --   & $-0.02$ & --   & -- & 0 \\
RP      & 0.77 & 0.55 & --   & --   & --   & --      & --   & -- & -- \\
PW Cox  & 2.25 & 0.59 & --   & --   & --   & --      & --   & -- & -- \\
tt-Cox  & 1.31 & 0.24 & --   & --   & --   & --      & --   & -- & -- \\
\bottomrule
\end{tabular}
\end{adjustbox}
\begin{tablenotes}
\item[] C, model with $\alpha$ estimated; B, $\alpha = 1$; A, Bayesian cure model; RP, Royston--Parmar; PW Cox, Cox model with a piecewise constant effect; tt-Cox, Cox model with a $\log t$ effect. smcure gives point estimates only, and the time-varying effect models do not estimate $\gamma$ or $\beta_1$. The cure models fix $h_2$ at zero.
\end{tablenotes}
\end{table*}

Scenario~1 asks what is lost by allowing a residual hazard when the cure model is correct. In this scenario model~A is the true model, so we compare model~C with model~A. If model~C estimates the hazard ratio and the regression parameters as well as model~A, the extra generality costs little. Table~\ref{tab:sim1} gives both comparisons.

The first two columns of Table~\ref{tab:sim1} concern the hazard ratio. Model~C has the same IRMSE as model~A (0.40), and its intervals cover the true $\log \mathrm{HR}(t)$ almost as often (0.92 against 0.94). Estimating a residual hazard therefore does not make the hazard ratio less accurate. The time-varying effect models do much worse, with IRMSE between 0.77 and 2.25. The true hazard ratio in this scenario, computed from the generating model, rises from 0.23 at one year to more than 100 at 8 years. The covariate delays the events of high-risk patients. In the group with $z = 0$ nearly all high-risk patients have the event early, and the remaining patients are cured, so the hazard of this group falls almost to zero. In the group with $z = 1$ many high-risk patients are still at risk, and its hazard stays clearly above zero. A ratio that rises this steeply is hard to follow for the time-varying effect models, whereas in the mixture models it follows from the model structure. Even the mixture models fall short of the nominal coverage near 8 years, where the hazard ratio is extreme.

The next columns concern the regression parameters. All methods estimate $\gamma$ and $\beta_1$ with negligible bias. Model~C does overestimate the level of $p(z)$, which averages 0.57 against a true value of 0.40 (Supplementary Table~S4), in line with Section~\ref{sec:ident}. The price of the more general model is otherwise one of precision. The 95\% credible interval for $\gamma$ under model~C is 1.28 times as wide as under model~A (0.94 against 0.73), and that for $\beta_1$ is 1.07 times as wide (0.64 against 0.60).

Finally, the last column of Table~\ref{tab:sim1} shows that the estimated residual hazard at 10 years is close to zero. Its average posterior median under model~C is 0.0005 per year, so model~C recognizes that the low-risk patients are cured. In summary, when the cure assumption holds, model~C is as accurate as the cure model for the hazard ratio and for $\gamma$ and $\beta_1$, loses some precision for $\gamma$, and does not recover the level of $p(z)$.

\subsection{Residual hazard}\label{sec:sim-residual}

\begin{figure*}[!t]
\centering
\includegraphics[width=\textwidth]{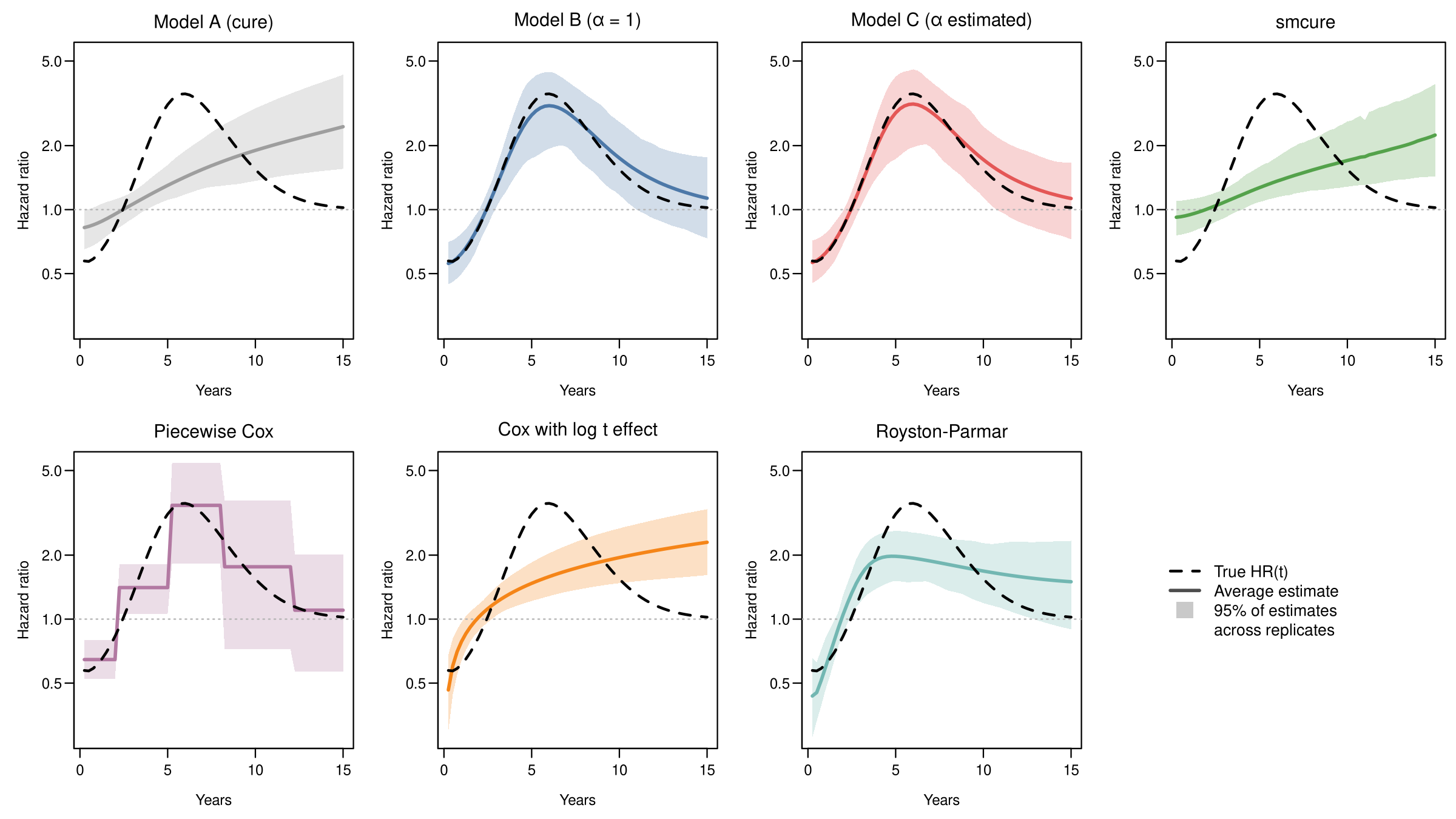}
\caption{Estimated hazard ratio curves in Scenario~3. The dashed line is the true $\mathrm{HR}(t)$, the solid line is the average of the estimates over the 100 replicates (posterior medians for models A, B and C), and the shaded band contains the central 95\% of the estimates across replicates. The vertical axis is on the log scale.\label{fig:sim3}}
\end{figure*}

Scenarios 2 and 3 ask how the cure models, which assume $h_2 = 0$, perform when the low-risk class is not cured but has a residual hazard of 0.02 per year. In Scenario~2 the covariate changes only the hazard within the high-risk class ($\beta_1 = -1.65$), and it changes neither the mixing proportion ($\gamma = 0$) nor the residual hazard. In Scenario~3 it changes both the mixing proportion and the hazard within the high-risk class ($\gamma = 0.5$, $\beta_1 = -1$). The cure models now rest on a false assumption, so the comparison of interest is between models B and C on one side and model~A and smcure on the other. The time-varying effect models are included for the hazard ratio. Table~\ref{tab:sim23} gives the results and Figure~\ref{fig:sim3} shows the estimated hazard ratio curves in Scenario~3. The curves for Scenario~2 are similar and are given in Supplementary Figure~S1.

\begin{table*}%
\caption{Results for Scenarios 2 and 3 (residual hazard; 100 replicates). IRMSE and coverage refer to $\log \mathrm{HR}(t)$ on the grid from 0.25 to 15 years. For $\gamma$ and $\beta_1$ the table gives the bias of the posterior median and the coverage of the 95\% credible interval. For the residual hazard $h_2$ at 10 years (true value 0.02 per year) it gives the average posterior median and the coverage.\label{tab:sim23}}
\begin{adjustbox}{max width=\textwidth,max totalheight=0.85\textheight,center}
\begin{tabular}{@{}lrrrrrrrr@{}}\toprule
 & \multicolumn{2}{c}{$\log \mathrm{HR}(t)$} & \multicolumn{2}{c}{$\gamma$} & \multicolumn{2}{c}{$\beta_1$} & \multicolumn{2}{c}{$h_2$ at 10 years} \\
\cmidrule{2-3}\cmidrule{4-5}\cmidrule{6-7}\cmidrule{8-9}
\textbf{Method} & \textbf{IRMSE} & \textbf{Coverage} & \textbf{Bias} & \textbf{Coverage} & \textbf{Bias} & \textbf{Coverage} & \textbf{Estimate} & \textbf{Coverage} \\
\midrule
\multicolumn{9}{@{}l}{\textit{Scenario 2} ($\gamma = 0$, $\beta_1 = -1.65$)} \\
C       & 0.21 & 0.94 & 0.07 & 1.00 & 0.21 & 0.94 & 0.019 & 0.96 \\
B       & 0.22 & 0.93 & 0.05 & 1.00 & 0.11 & 0.97 & 0.019 & 0.95 \\
A       & 0.61 & 0.28 & 1.31 & 0.00 & 0.62 & 0.00 & 0     & --   \\
smcure  & 0.66 & --   & 0.05 & --   & 1.12 & --   & 0     & --   \\
RP      & 0.34 & 0.65 & --   & --   & --   & --   & --    & --   \\
PW Cox  & 0.37 & 0.81 & --   & --   & --   & --   & --    & --   \\
tt-Cox  & 0.48 & 0.34 & --   & --   & --   & --   & --    & --   \\
\midrule
\multicolumn{9}{@{}l}{\textit{Scenario 3} ($\gamma = 0.5$, $\beta_1 = -1$)} \\
C       & 0.21 & 0.95 & 0.14    & 0.99 & 0.14 & 0.96 & 0.019 & 0.96 \\
B       & 0.22 & 0.94 & 0.07    & 0.99 & 0.05 & 0.96 & 0.019 & 0.94 \\
A       & 0.60 & 0.26 & 0.49    & 0.79 & 0.53 & 0.07 & 0     & --   \\
smcure  & 0.58 & --   & $-0.09$ & --   & 0.75 & --   & 0     & --   \\
RP      & 0.37 & 0.60 & --      & --   & --   & --   & --    & --   \\
PW Cox  & 0.37 & 0.81 & --      & --   & --   & --   & --    & --   \\
tt-Cox  & 0.54 & 0.27 & --      & --   & --   & --   & --    & --   \\
\bottomrule
\end{tabular}
\end{adjustbox}
\begin{tablenotes}
\item[] Abbreviations as in Table~\ref{tab:sim1}. The cure models fix $h_2$ at zero.
\end{tablenotes}
\end{table*}

The first two columns of Table~\ref{tab:sim23} show that the cure models estimate the hazard ratio poorly. Their IRMSE is about three times that of models B and C (0.58 to 0.66 against 0.21 to 0.22), and the intervals of model~A cover the true $\log \mathrm{HR}(t)$ only 26\% to 28\% of the time.

Figure~\ref{fig:sim3} shows where the cure models go wrong. The true hazard ratio in Scenario~3 has three phases. It is below one in the first two years, because the high-risk patients with $z = 1$ have their events later ($\beta_1 = -1$). It then rises to a peak of 3.5 at year 6, when most high-risk patients with $z = 0$ have already had the event while those with $z = 1$ are still having theirs. Finally it falls back toward one, because by then almost all patients still at risk in both groups belong to the low-risk class, and the low-risk class has the same residual hazard of 0.02 per year whatever the value of $z$. This last phase cannot be represented by a cure model. In a cure model the low-risk patients never have the event, so every late event must come from high-risk patients who have not yet had it. Because the high-risk patients with $z = 1$ have their events later, the group with $z = 1$ always retains relatively more of them, and the estimated hazard ratio keeps increasing. The cure models therefore produce a curve that rises throughout follow-up and misses both the peak and the return toward one. At 5 years, for example, the true hazard ratio computed from the generating model is 3.12, and model~A estimates 1.30 on average (Supplementary Table~S3). Models B and C contain the residual hazard and follow all three phases, and model~C has an average estimate of 2.85 at 5 years with coverage 0.91 (Supplementary Table~S3).

The time-varying effect models do better than the cure models but are limited by the shapes they allow. The Royston--Parmar model is the most accurate of them (IRMSE 0.34 and 0.37), but its smooth time-varying effect flattens the peak, with an average estimate of 1.97 at 5 years in Scenario~3 (Supplementary Table~S3). The piecewise Cox model can only follow the curve in steps over fixed intervals, and the Cox model with a $\log t$ effect can only produce a monotone curve, so it misses the return toward one in the same way as the cure models.

The columns for $\gamma$ and $\beta_1$ in Table~\ref{tab:sim23} show that the cure models also split the effect of the covariate wrongly, and that the two implementations fail in different ways. In Scenario~2 the covariate has no effect on the mixing proportion, but model~A estimates $\gamma$ with a bias of 1.31 and never covers the true value. It attributes the late events among patients with $z = 1$ to a larger high-risk class, and in doing so it also biases $\beta_1$ toward zero (bias 0.62). The smcure fit estimates $\gamma$ correctly but biases $\beta_1$ toward zero much more strongly (bias 1.12), so that a strong delay of events becomes a weak one. Either way, a cure model would wrongly conclude that the covariate changes how many patients have the event rather than when. Models B and C have small biases for both parameters (at most 0.21) and coverage between 0.94 and 1.00.

The last two columns concern the residual hazard. Models B and C estimate it at 0.019 per year at 10 years, against a true value of 0.02, with coverage 0.94 to 0.96, whereas the cure models set it to zero by assumption. As expected from Section~\ref{sec:ident}, model~C overestimates the level of $p(z)$, which is 0.57 on average for $z = 0$ in Scenario~2 against a true value of 0.40 (Supplementary Table~S4), while the difference between the two groups, $\gamma$, is estimated without appreciable bias. The likelihood is flat for large $\alpha$, so the posterior of $\alpha$ leans toward values above one, with an average posterior median of 1.67 in Scenario~2 (Supplementary Table~S4). A larger $\alpha$ is offset by a larger $\gamma_0$ in \eqref{eq:logitw1}, which raises $p(z)$. Model~B, which fixes $\alpha$ at its true value of one, estimates $p(z)$ without bias.

In summary, when the low-risk class has a residual hazard, the cure models misrepresent both the hazard ratio over time and its decomposition, while models B and C recover both. Model~C does so without knowing that $\alpha = 1$. The cost is that it overestimates the level of $p(z)$ in both scenarios (Supplementary Table~S4).

\subsection{Role of $\alpha$}\label{sec:sim-alpha}

\begin{figure*}[!t]
\centering
\includegraphics[width=\textwidth]{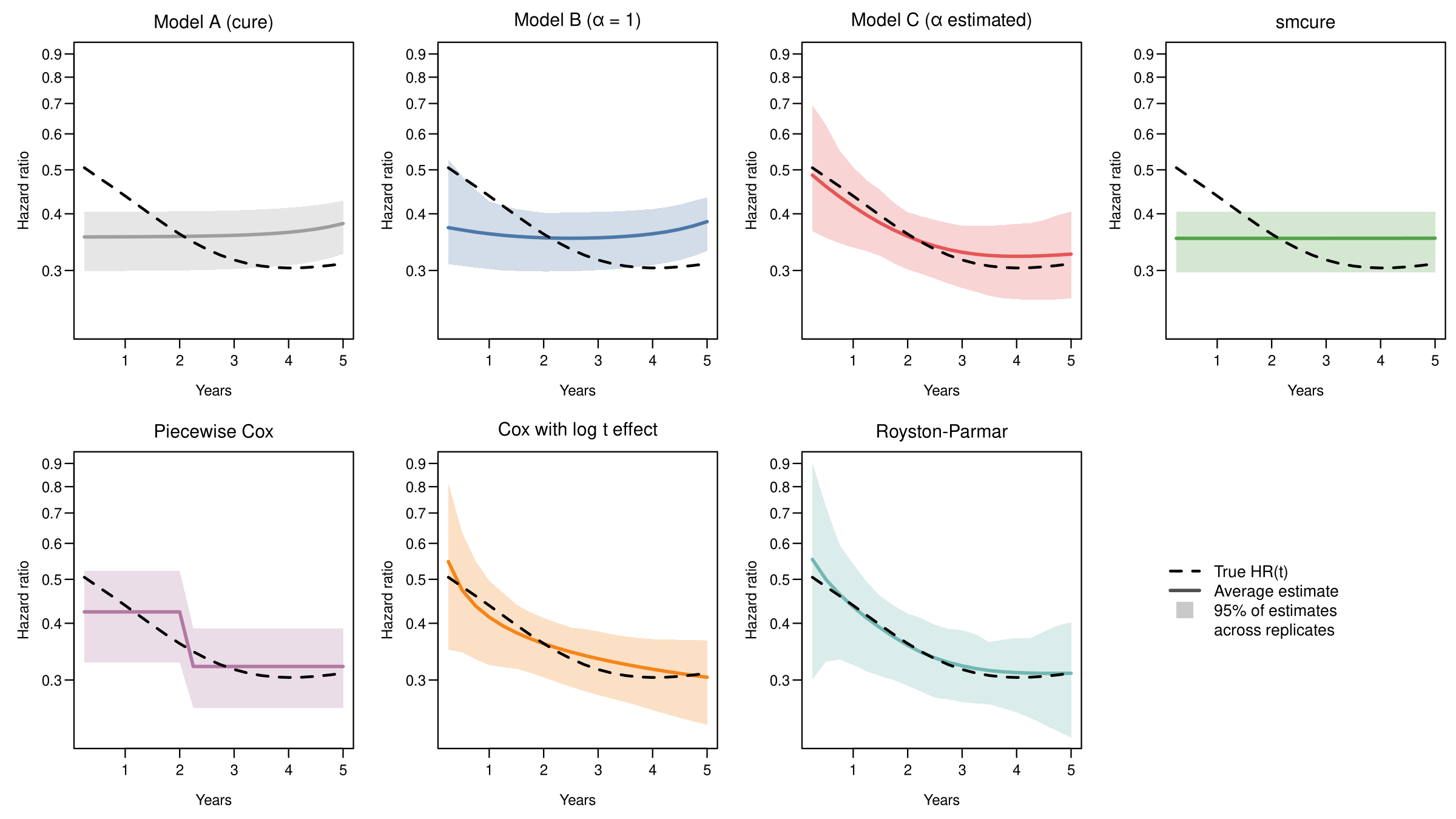}
\caption{Estimated hazard ratio curves in Scenario~5 ($\alpha = -1$), up to 5 years. The dashed line is the true $\mathrm{HR}(t)$, the solid line is the average of the estimates over the 100 replicates (posterior medians for models A, B and C), and the shaded band contains the central 95\% of the estimates across replicates. The vertical axis is on the log scale.\label{fig:sim5}}
\end{figure*}

Scenarios 4 and 5 ask what is gained by estimating $\alpha$. In both, the data are generated from the $\alpha$-mixture itself. In Scenario~4, $\alpha = 3$, so the patients still at risk lose their high-risk members faster than in a latent class model. In Scenario~5, $\alpha = -1$, so the proportion of high-risk patients among those still at risk increases over time (Section~\ref{sec:w1}). The main comparison is between model~C, which estimates $\alpha$, and model~B, which fixes it at one. In Scenario~5 the hazard ratio is evaluated up to 5 years, since almost all patients with $z = 0$ have had the event by year 6. Table~\ref{tab:sim45} gives the results and Figure~\ref{fig:sim5} shows the hazard ratio curves in Scenario~5.

\begin{table*}%
\caption{Results for Scenarios 4 ($\alpha = 3$) and 5 ($\alpha = -1$) (100 replicates). IRMSE and coverage refer to $\log \mathrm{HR}(t)$ on the grid from 0.25 to 15 years in Scenario~4 and to 5 years in Scenario~5. For $\beta_1$ (true value $-1$) the table gives the bias of the posterior median and the coverage of the 95\% credible interval. For $p(0)$, the mixing proportion when $z = 0$ (true value 0.40), and for $\alpha$, it gives the average posterior median and the coverage.\label{tab:sim45}}
\begin{adjustbox}{max width=\textwidth,max totalheight=0.85\textheight,center}
\begin{tabular}{@{}lrrrrrrrr@{}}\toprule
 & \multicolumn{2}{c}{$\log \mathrm{HR}(t)$} & \multicolumn{2}{c}{$\beta_1$} & \multicolumn{2}{c}{$p(0)$} & \multicolumn{2}{c}{$\alpha$} \\
\cmidrule{2-3}\cmidrule{4-5}\cmidrule{6-7}\cmidrule{8-9}
\textbf{Method} & \textbf{IRMSE} & \textbf{Coverage} & \textbf{Bias} & \textbf{Coverage} & \textbf{Estimate} & \textbf{Coverage} & \textbf{Estimate} & \textbf{Coverage} \\
\midrule
\multicolumn{9}{@{}l}{\textit{Scenario 4} ($\alpha = 3$)} \\
C       & 0.20 & 0.94 & $-0.07$ & 0.94 & 0.31 & 1.00 & 1.97 & 1.00 \\
B       & 0.20 & 0.95 & $-0.13$ & 0.92 & 0.18 & 0.15 & 1 (fixed) & -- \\
A       & 0.40 & 0.58 & 0.96    & 0.01 & 0.64 & 0.07 & 1 (fixed) & -- \\
smcure  & 0.40 & --   & 1.01    & --   & 0.44 & --   & --   & --   \\
RP      & 0.29 & 0.80 & --      & --   & --   & --   & --   & --   \\
PW Cox  & 0.37 & 0.84 & --      & --   & --   & --   & --   & --   \\
tt-Cox  & 0.44 & 0.44 & --      & --   & --   & --   & --   & --   \\
\midrule
\multicolumn{9}{@{}l}{\textit{Scenario 5} ($\alpha = -1$)} \\
C       & 0.11 & 0.93 & 0.04    & 0.99 & 0.49 & 0.97 & $-0.80$ & 0.97 \\
B       & 0.19 & 0.55 & $-0.06$ & 0.90 & 0.99 & 0.00 & 1 (fixed) & -- \\
A       & 0.20 & 0.44 & $-0.04$ & 0.93 & 1.00 & 0.00 & 1 (fixed) & -- \\
smcure  & 0.19 & --   & $-0.04$ & --   & 1.00 & --   & --   & --   \\
RP      & 0.13 & 0.95 & --      & --   & --   & --   & --   & --   \\
PW Cox  & 0.14 & 0.89 & --      & --   & --   & --   & --   & --   \\
tt-Cox  & 0.12 & 0.91 & --      & --   & --   & --   & --   & --   \\
\bottomrule
\end{tabular}
\end{adjustbox}
\begin{tablenotes}
\item[] Abbreviations as in Table~\ref{tab:sim1}.
\end{tablenotes}
\end{table*}

In Scenario~4, fixing $\alpha$ at one does not harm the hazard ratio. Models B and C have the same IRMSE (0.20) and nominal coverage, whereas the cure models have twice the error and the Royston--Parmar model is in between. Both models also estimate $\beta_1$ well, while the cure models lose the effect of the covariate almost entirely, with a bias close to one for a true value of $-1$. The difference between models B and C lies in the mixing proportion. Model~B estimates $p(0)$ at 0.18 against a true value of 0.40, and its intervals cover the truth in only 15\% of the replicates. The reason can be seen from \eqref{eq:logitw1}. With $\alpha = 3$, the log odds of high-risk patients among those still at risk fall three times as fast as with $\alpha = 1$, so the high-risk patients leave the group still at risk quickly. Model~B fixes $\alpha$ at one and cannot reproduce this fast decline. It offsets this by starting with fewer high-risk patients, that is, with a smaller $p(0)$. Model~C is closer, at 0.31, and covers the truth in every replicate. Its estimate of $\alpha$ is less satisfactory. The average posterior median is 1.97 against a true value of 3, and although the intervals always contain 3, they are about 3.7 units wide. A check on the first 10 replicates shows that the size of $\alpha$ is not determined by the data (Supplementary Section~S2.4). The maximum log-likelihood changes by less than one unit on average as $\alpha$ moves between 1 and 6. When the prior for $\alpha$ is widened to $N(0, 10^2)$, the posterior median of $\alpha$ in these replicates averages 6.5 instead of 2.0. The estimate of $\alpha$ therefore follows the prior, which is the weak identification described in Section~\ref{sec:ident}.

In Scenario~5 fixing $\alpha$ at one does harm the hazard ratio. The true hazard ratio, computed from the generating model, decreases from 0.50 to 0.31 over the first 5 years (Figure~\ref{fig:sim5}). Models A and B, and smcure, estimate an almost constant hazard ratio of about 0.36 and miss this decrease. The intervals of models A and B cover the true $\log \mathrm{HR}(t)$ only 44\% and 55\% of the time (Table~\ref{tab:sim45}). The reason is the direction in which the group of patients still at risk changes. With $\alpha < 0$ the proportion of high-risk patients among those still at risk increases over time. A model with $\alpha = 1$ cannot produce this, because in that model the high-risk patients leave the group still at risk first, so their proportion can only decrease. The best such a model can do is to keep this proportion constant. It does so by placing almost every patient in the high-risk component, with $p(0)$ between 0.99 and 1.00 (Table~\ref{tab:sim45}). With nearly all patients in one component there is no selection, and the model reduces to a single proportional hazards model. Its hazard ratio is then $e^{\beta_1}$ at all times. Model~C estimates a negative $\alpha$ ($-0.80$ on average, coverage 0.97; Table~\ref{tab:sim45}), follows the decrease of the hazard ratio, and has half the IRMSE of model~B (0.11 against 0.19) with coverage 0.93. In this scenario the time-varying effect models do as well as model~C, because the true curve is smooth and monotone.

In summary, estimating $\alpha$ matters most when the proportion of high-risk patients among those still at risk increases over time, a pattern that a model with $\alpha = 1$ cannot represent. When selection is merely faster than in a latent class model, fixing $\alpha$ at one still gives the correct hazard ratio but a wrong level of $p(z)$. The data determine the sign of $\alpha$ in both scenarios, but in Scenario~4 they do not determine its magnitude.

\subsection{Baseline shape}\label{sec:sim-baseline}

Scenario~6 asks whether the conclusions of Scenario~2 depend on the Weibull form of the high-risk baseline hazard. The two scenarios are identical except that in Scenario~6 the high-risk class has a log-normal baseline hazard, which rises to a peak at about 3 years and then falls. None of the methods assumes this shape. Models A, B and C represent the baseline hazards by B-splines, so the question is whether the splines with the knots of Section~\ref{sec:model} are flexible enough. Table~\ref{tab:sim6} gives the results.

\begin{table*}%
\caption{Results for Scenario~6 (log-normal high-risk baseline; 100 replicates). IRMSE and coverage refer to $\log \mathrm{HR}(t)$ on the grid from 0.25 to 15 years. For $\gamma$ (true value 0) and $\beta_1$ (true value $-1.65$) the table gives the bias of the posterior median and the coverage of the 95\% credible interval. For the residual hazard $h_2$ at 10 years (true value 0.02 per year) it gives the average posterior median and the coverage.\label{tab:sim6}}
\begin{adjustbox}{max width=\textwidth,max totalheight=0.85\textheight,center}
\begin{tabular}{@{}lrrrrrrrr@{}}\toprule
 & \multicolumn{2}{c}{$\log \mathrm{HR}(t)$} & \multicolumn{2}{c}{$\gamma$} & \multicolumn{2}{c}{$\beta_1$} & \multicolumn{2}{c}{$h_2(10)$} \\
\cmidrule{2-3}\cmidrule{4-5}\cmidrule{6-7}\cmidrule{8-9}
\textbf{Method} & \textbf{IRMSE} & \textbf{Coverage} & \textbf{Bias} & \textbf{Coverage} & \textbf{Bias} & \textbf{Coverage} & \textbf{Estimate} & \textbf{Coverage} \\
\midrule
C       & 0.21 & 0.94 & $-0.36$ & 0.98 & 0.40 & 0.89 & 0.018 & 0.96 \\
B       & 0.21 & 0.93 & $-0.38$ & 0.98 & 0.38 & 0.92 & 0.018 & 0.94 \\
A       & 0.42 & 0.39 & 1.02    & 0.26 & 0.55 & 0.03 & 0     & --   \\
smcure  & 0.50 & --   & $-0.14$ & --   & 1.06 & --   & 0     & --   \\
RP      & 0.23 & 0.90 & --      & --   & --   & --   & --    & --   \\
PW Cox  & 0.36 & 0.83 & --      & --   & --   & --   & --    & --   \\
tt-Cox  & 0.41 & 0.49 & --      & --   & --   & --   & --    & --   \\
\bottomrule
\end{tabular}
\end{adjustbox}
\begin{tablenotes}
\item[] Abbreviations as in Table~\ref{tab:sim1}.
\end{tablenotes}
\end{table*}

The hazard ratio is estimated as well as in Scenario~2. Models B and C have IRMSE 0.21 and coverage close to 0.95, the same values as with the Weibull baseline (Table~\ref{tab:sim23}). The true hazard ratio, computed from the generating model, rises from 0.30 at one year to 1.19 at 5 years and 1.78 at 10 years, and the average estimates of model~C at these times are 0.34, 1.13 and 1.83 (Supplementary Table~S3). The residual hazard is also recovered, with an average estimate of 0.018 against a true value of 0.02.

The parameters $\gamma$ and $\beta_1$ are recovered less well than in Scenario~2. Under models B and C the estimate of $\beta_1$ is biased toward zero by about 0.4, compared with 0.11 and 0.21 in Scenario~2 (Tables~\ref{tab:sim23} and~\ref{tab:sim6}). The estimate of $\gamma$ is too low by about 0.37, whereas in Scenario~2 its bias was below 0.1. Since the two scenarios differ only in the baseline shape, the additional bias comes from approximating the log-normal hazard with a few knots. The 95\% credible intervals for these parameters are wide, with an average width of about 2.7 for $\gamma$ and 1.4 for $\beta_1$ (Supplementary Table~S4). A bias of about 0.4 is therefore small compared with half the width of the intervals, and the intervals still contain the true values in 89\% to 98\% of the replicates (Table~\ref{tab:sim6}). The hazard ratio is less affected than the parameters because a change in $\beta_1$ can be partly offset by changes in $\gamma$ and in the baseline hazards that leave $S(t \mid \BF z)$, and therefore $\mathrm{HR}(t)$, nearly the same (Section~\ref{sec:ident}).

The other methods behave as in Scenario~2. The cure models have twice the IRMSE of models B and C, and model~A again moves the bias into $\gamma$ (bias 1.02) while smcure biases $\beta_1$ toward zero (bias 1.06). The Royston--Parmar model is close to models B and C here (IRMSE 0.23, coverage 0.90), since the true hazard ratio has a lower peak than in Scenario~2 (about 1.8 against 2.8) and is easier to follow with a smooth time-varying effect. The piecewise Cox model and the Cox model with a $\log t$ effect remain limited by their shapes. At 5 years, for example, their average estimates are 0.59 and 0.90 against a true value of 1.19 (Supplementary Table~S3).

In summary, a baseline shape that the splines do not match exactly has little effect on the hazard ratio and the residual hazard, which are the quantities identified by the data. It does increase the bias in $\gamma$ and $\beta_1$, which should therefore be interpreted together with their intervals.

Across the six scenarios, model~C estimates the hazard ratio at least as well as the other mixture models and the time-varying effect models. When the cure assumption holds it loses little against the cure model (Scenario~1). When a residual hazard is present it avoids the structural failure of the cure models (Scenarios 2, 3 and 6). Estimating $\alpha$ matters most when the proportion of high-risk patients among those still at risk increases over time (Scenario~5). The level of the mixing proportion $p(\BF z)$ and the magnitude of $\alpha$ are less well determined, in line with Section~\ref{sec:ident}.

%% =====================================================================
\section{Application to breast cancer recurrence}\label{sec:application}

Patients with estrogen receptor (ER) positive breast cancer relapse less often than patients with ER-negative tumors in the first years after diagnosis, but they keep relapsing at a steady rate for 20 years or more, whereas relapses in ER-negative patients become uncommon after about 5 years.\cite{Pan2017,Colleoni2016} The hazard ratio for ER status is therefore below one early in follow-up and above one later. This is the kind of pattern described in Section~\ref{sec:w1}, and it can be read in two ways that lead to different clinical conclusions. Under a cure model, ER-negative patients still at risk after 5 years are mostly cured, and ER status changes the proportion of patients who will ever relapse. Under the $\alpha$-mixture model, ER-negative patients may keep a small residual hazard, and ER status may change when relapses occur rather than how many patients relapse.

We analyze two cohorts. The METABRIC cohort is the main example (Section~\ref{sec:app-metabric}), and the Rotterdam tumor bank is used to check whether the findings replicate (Section~\ref{sec:app-rotterdam}). In both cohorts the covariate is $z = 1$ for ER-positive and $z = 0$ for ER-negative tumors, and it enters both $p(z)$ and the two components. The main analysis thus compares ER-positive with ER-negative patients as they occur in each cohort, without adjustment for other factors. This is the comparison behind most reports of the reversal, and it defines a single hazard ratio curve that all seven methods estimate. An analysis adjusted for other prognostic factors is summarized at the end of Section~\ref{sec:app-metabric} and reported in full in the Supplementary Material. We fit the seven methods of Section~\ref{sec:sim} with the priors of Section~\ref{sec:inference}. Each Bayesian model is run with four chains of 10,000 burn-in and 10,000 retained iterations, and the chains of model~C start at $\alpha = -1$, 0, 1 and 2. We ask three questions. The first is whether each method follows the hazard ratio seen in the data, which is below one early and above one later. In Section~\ref{sec:sim} the cure models gave a hazard ratio that kept rising at late times even when the true one did not, and we check whether the same happens here. The second is how often ER-negative patients still relapse after the first years, which is measured by their residual hazard. The third is which conclusions the data can support. As discussed in Section~\ref{sec:ident}, some quantities, such as the residual hazard of ER-negative patients, are determined by the data, while others, such as the effect of ER on the mixing proportion, depend on the assumptions of the model.

\begin{figure*}[!t]
\centering
\includegraphics[width=\textwidth]{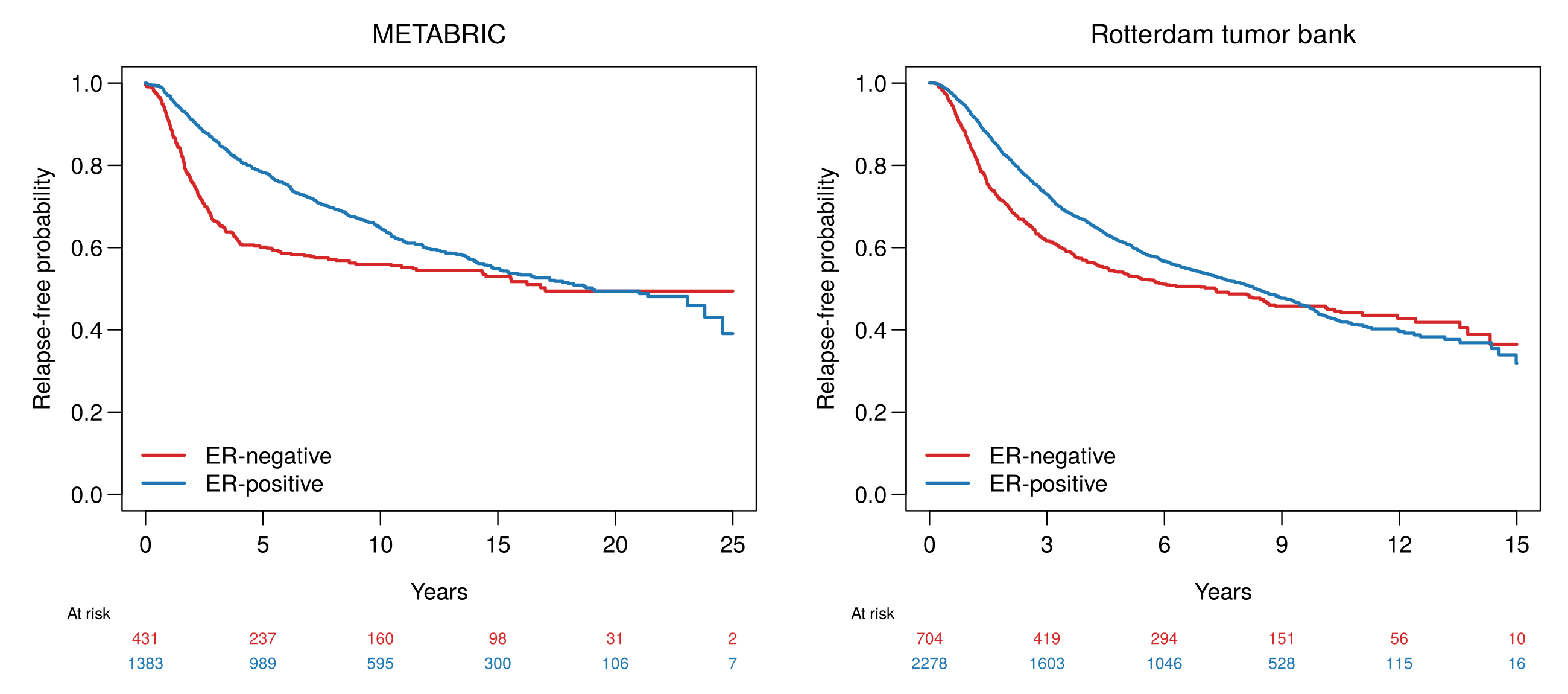}
\caption{Kaplan--Meier curves by ER status in METABRIC (left) and in the Rotterdam tumor bank (right), with the number of patients at risk below each panel. The event is relapse or death from breast cancer in METABRIC and relapse in Rotterdam.\label{fig:app-km}}
\end{figure*}

\subsection{METABRIC}\label{sec:app-metabric}

The METABRIC cohort contains clinical and genomic data on women treated for primary breast cancer in the United Kingdom and Canada.\cite{Curtis2012,Pereira2016} We use the 1,814 patients with complete clinical data. The event is relapse of the cancer or death from breast cancer, whichever comes first. A relapse means that the cancer comes back, either in the breast area or elsewhere in the body. This endpoint is commonly called relapse-free survival. Patients who die of other causes are treated as censored at the time of death, so the hazards in this analysis concern breast cancer only. There are 737 events, 543 among the 1,383 ER-positive patients and 194 among the 431 ER-negative patients. The median follow-up, estimated by the reverse Kaplan--Meier method, is 12.8 years, and the longest is 29.2 years (Supplementary Table~S9). Figure~\ref{fig:app-km} (left) shows the Kaplan--Meier curves. The curve for ER-negative patients drops quickly in the first 5 years and then declines only slowly, from 0.60 at 5 years to 0.53 at 15 years. The curve for ER-positive patients declines steadily, from 0.78 at 5 years to 0.55 at 15 years (Supplementary Table~S9), and the two curves cross at about 19 years. The observed relapse rates show the same pattern. The observed rate in an interval is the number of events in that interval divided by the total time that patients were followed during it. We give it per 100 person-years, that is, per 100 years of follow-up summed over patients. A rate of 1.7 per 100 person-years corresponds to a hazard of 0.017 per year. ER-negative patients relapse at 13.5 per 100 person-years in the first 2 years and at 1.2 to 1.7 per 100 person-years between 5 and 12 years, while ER-positive patients relapse at 3.8 to 5.1 per 100 person-years throughout the first 12 years (Supplementary Table~S10).

\begin{figure*}[!t]
\centering
\includegraphics[width=\textwidth]{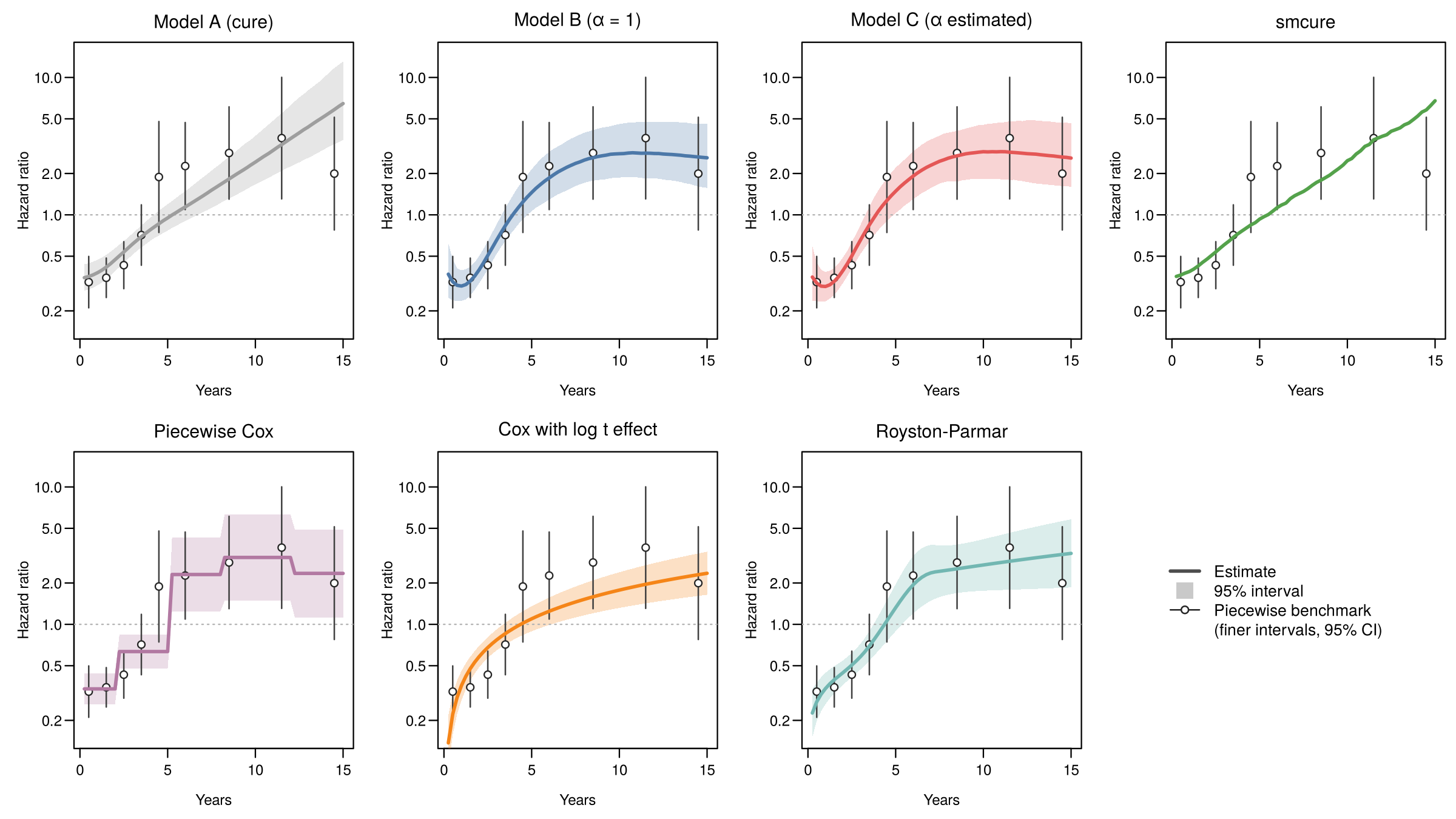}
\caption{METABRIC: estimated hazard ratio for ER-positive versus ER-negative patients up to 15 years. The line is the posterior median for models A, B and C and the point estimate for the other methods, and the band is the 95\% credible or confidence interval (no interval is available for smcure). The points and bars are piecewise Cox estimates with 95\% confidence intervals on the intervals 0--1, 1--2, 2--3, 3--4, 4--5, 5--7, 7--10, 10--13 and 13--16 years, which serve as a reference from the data. The vertical axis is on the log scale.\label{fig:app-hr}}
\end{figure*}

The crossing of the survival curves is not a separate feature of the data. It is the cumulative result of a hazard ratio that is below one early and above one later. The hazards cross at about 4 years (Figure~\ref{fig:app-hr}). ER-positive patients have far fewer events in the first years, however, and it takes many years of higher hazard before the proportion of ER-positive patients still at risk falls to that of ER-negative patients. This happens at about 19 years, where the Kaplan--Meier curves in Figure~\ref{fig:app-km} cross. It follows from the hazard ratio over time together with the hazard of ER-negative patients. We compare the methods through the hazard ratio, because it shows directly when and how the effect of ER changes. Beyond 20 years only 31 ER-negative and 106 ER-positive patients remain at risk (Supplementary Table~S10), and the shape of the curves there is uncertain.

Figure~\ref{fig:app-hr} shows the estimated hazard ratio for each method. The points are hazard ratios from a Cox model in which the effect of ER may differ between short time intervals. They show a hazard ratio of about 0.33 in the first two years, values above one from year 4, between 2.3 and 3.6 from year 5 to year 13, and 2.0 between 13 and 16 years (Supplementary Table~S11). Models B and C follow these points closely. Under model~C the hazard ratio is 0.30 at 1 year, 1.49 at 5 years, 2.88 at 10 years and 2.59 at 15 years. The two cure models behave as in Section~\ref{sec:sim-residual}. Their hazard ratio is somewhat too high in the first year and too low around year 5, and it keeps rising after year 10, to 6.46 (model~A) and 6.76 (smcure) at 15 years. The data do not support this increase. The piecewise estimate for 13 to 16 years is 2.0, and the observed relapse rates between 15 and 20 years are 1.7 and 2.2 per 100 person-years for ER-negative and ER-positive patients (Supplementary Tables~S10 and~S11). The reason is the one given in Section~\ref{sec:sim-residual}. In a cure model the cured patients never relapse, so the model can only attribute the late relapses of ER-negative patients to the few uncured ER-negative patients who have not yet relapsed. As these patients relapse in turn, the fitted hazard of ER-negative patients falls toward zero. The hazard of ER-positive patients does not, because many of their uncured patients relapse late, so the ratio keeps rising. In the data, however, ER-negative patients still relapse at about 1 to 2 per 100 person-years after year 5. Among the time-varying effect models, the Royston--Parmar model agrees with model~C up to about 10 years and then rises to 3.28 at 15 years, the Cox model with a $\log t$ effect gives a smooth monotone curve that is too low between years 5 and 13, and the piecewise Cox model follows the reference in steps.

\begin{table*}%
\caption{Results for ER status in the two cohorts. The hazard ratio $\mathrm{HR}(t)$ of ER-positive versus ER-negative patients is the posterior median for models A, B and C and the point estimate for smcure and the Royston--Parmar model (RP). For $\gamma$, $\beta_1$ and $\alpha$ the table gives the posterior median and 95\% credible interval (for smcure in METABRIC, the estimate and a 95\% bootstrap interval from 200 resamples). $h_2(10)$ is the posterior median of the residual hazard of ER-negative patients at 10 years, per year. It is zero by assumption in the cure models.\label{tab:app}}
\begin{adjustbox}{max width=\textwidth,max totalheight=0.85\textheight,center}
\begin{tabular}{@{}lrrrrcccrr@{}}\toprule
 & \multicolumn{4}{c}{$\mathrm{HR}(t)$} & & & & & \\
\cmidrule{2-5}
\textbf{Method} & \textbf{1 y} & \textbf{5 y} & \textbf{10 y} & \textbf{15 y} & $\gamma$ & $\beta_1$ & $\alpha$ & $h_2(10)$ & \textbf{LPML} \\
\midrule
\multicolumn{10}{@{}l}{\textit{METABRIC} ($n = 1814$, 737 events)} \\
A & 0.38 & 0.95 & 2.42 & 6.46 & 1.34 [0.51, 2.72] & $-1.53$ [$-1.83$, $-1.19$] & 1 (fixed) & 0 & $-2926.6$ \\
B & 0.30 & 1.45 & 2.79 & 2.60 & $-0.35$ [$-1.52$, 1.01] & $-1.37$ [$-2.05$, $-0.64$] & 1 (fixed) & 0.010 & $-2918.4$ \\
C & 0.30 & 1.49 & 2.88 & 2.59 & $-0.28$ [$-1.42$, 1.48] & $-1.36$ [$-2.02$, $-0.78$] & 1.62 [0.52, 3.59] & 0.010 & $-2918.5$ \\
smcure & 0.39 & 0.93 & 2.48 & 6.76 & 1.07 [0.58, 1.50] & $-1.46$ [$-1.76$, $-1.19$] & -- & 0 & -- \\
RP & 0.34 & 1.32 & 2.71 & 3.28 & -- & -- & -- & -- & -- \\
\midrule
\multicolumn{10}{@{}l}{\textit{Rotterdam} ($n = 2982$, 1518 events; last column of $\mathrm{HR}(t)$ at 12 years)} \\
A & 0.61 & 1.24 & 2.83 & 4.16 & 1.41 [0.61, 2.74] & $-0.95$ [$-1.17$, $-0.70$] & 1 (fixed) & 0 & $-5036.1$ \\
B & 0.52 & 1.59 & 2.02 & 2.00 & 0.91 [$-0.21$, 2.32] & $-1.20$ [$-1.58$, $-0.76$] & 1 (fixed) & 0.025 & $-5032.7$ \\
C & 0.52 & 1.59 & 2.02 & 1.97 & 0.89 [$-0.18$, 2.27] & $-1.14$ [$-1.77$, $-0.71$] & 1.11 [0.27, 2.79] & 0.025 & $-5032.9$ \\
smcure & 0.63 & 1.23 & 3.04 & 4.75 & 0.67 & $-0.77$ & -- & 0 & -- \\
RP & 0.50 & 1.52 & 1.88 & 1.98 & -- & -- & -- & -- & -- \\
\bottomrule
\end{tabular}
\end{adjustbox}
\begin{tablenotes}
\item[] A, Bayesian cure model; B, $\alpha$-mixture model with $\alpha = 1$; C, $\alpha$-mixture model with $\alpha$ estimated; smcure, semiparametric cure model; RP, Royston--Parmar model; LPML, log pseudo-marginal likelihood (larger is better).
\end{tablenotes}
\end{table*}

The upper part of Table~\ref{tab:app} summarizes the estimates. The first four columns repeat the hazard ratios at selected times. The next three columns give the coefficients $\gamma$ and $\beta_1$ for ER and the mixing power $\alpha$. The coefficient $\gamma$ is the log odds ratio of the mixing proportion for ER-positive against ER-negative patients, and $\beta_1$ is the log hazard ratio within the high-risk component. All four mixture models agree on $\beta_1$, which lies between $-1.36$ and $-1.53$. Under model~C, for example, $\beta_1 = -1.36$ corresponds to a hazard ratio of $e^{-1.36} = 0.26$, so that within the high-risk component ER-positive patients relapse at about a quarter of the rate of ER-negative patients. They disagree on $\gamma$. Both cure models find that ER-positive patients are clearly more likely to belong to the high-risk component, with $\gamma = 1.34$ under model~A and 1.07 under smcure, and intervals that exclude zero. Under models B and C, $\gamma$ is close to zero and its interval is wide. In the cure models this effect is needed to produce the late relapses of ER-positive patients, since those patients cannot have a residual hazard. Models B and C explain part of these late relapses by the residual hazard instead. The residual hazard is best determined for ER-negative patients, because nearly all of their high-risk patients relapse in the first years (Section~\ref{sec:ident}). The column $h_2(10)$ gives its estimate at 10 years. Under model~C the posterior median is 0.010 per year, or 1.0 per 100 person-years, with a 95\% credible interval from 0.5 to 1.7 per 100 person-years (Supplementary Table~S12). This agrees with the observed relapse rates of 0.8 to 1.7 per 100 person-years after year 5 (Supplementary Table~S10). The last column shows that models B and C predict the data better than model~A. Under model~C the posterior median of $\alpha$ is 1.62 (95\% interval 0.52 to 3.59; Table~\ref{tab:app}). Its sign is positive, as in a latent class model, and following Section~\ref{sec:ident} we do not interpret its magnitude.

\begin{figure*}[!t]
\centering
\includegraphics[width=\textwidth]{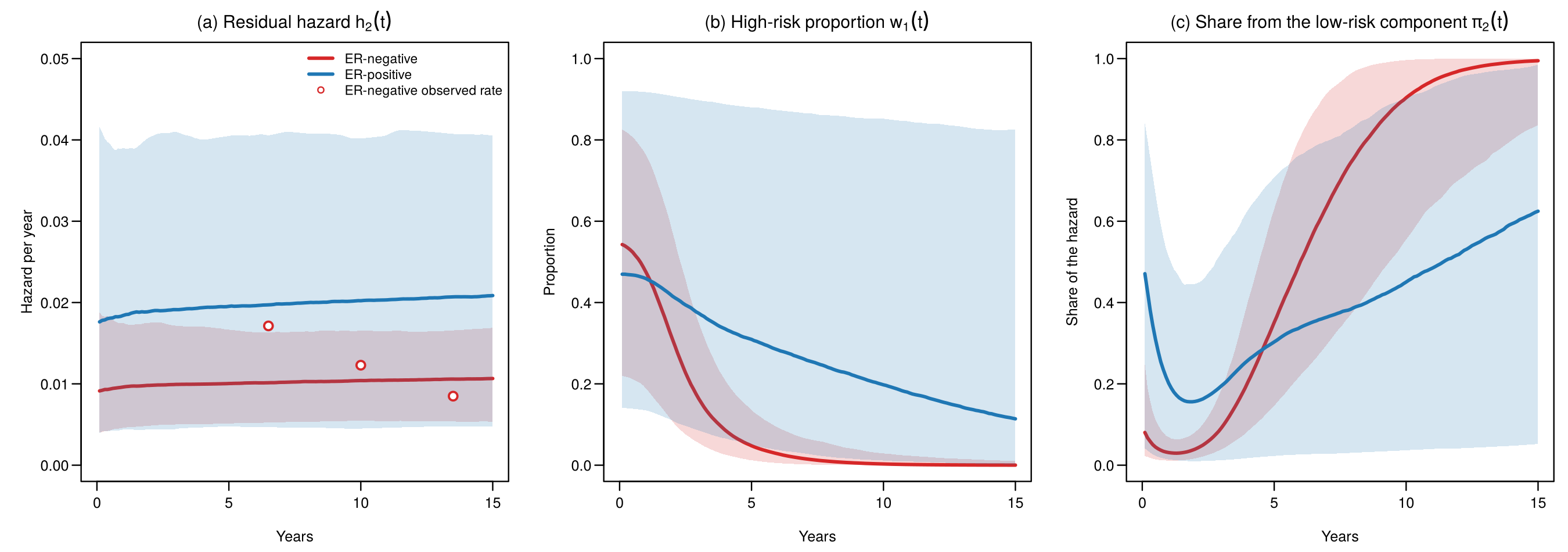}
\caption{METABRIC, model~C: (a) residual hazard $h_2(t)$, (b) proportion $w_1(t)$ of high-risk patients among the patients still at risk and (c) share $\pi_2(t)$ of the population hazard that comes from the low-risk component, by ER status. Lines are posterior medians and bands are 95\% credible intervals. The points in (a) are observed relapse rates of ER-negative patients in the intervals 5--8, 8--12 and 12--15 years.\label{fig:app-decomp}}
\end{figure*}

Figure~\ref{fig:app-decomp} shows the decomposition under model~C. Panel~(b) gives the proportion of high-risk patients among the patients still at risk. For ER-negative patients it falls from about 0.55 at the start to 0.05 at 5 years and to almost zero by 10 years (Supplementary Table~S12), so the high-risk ER-negative patients have nearly all relapsed within 5 years. For ER-positive patients it falls slowly, to 0.31 at 5 years and 0.20 at 10 years. Panel~(c) gives the share of the hazard that comes from the low-risk component. For ER-negative patients this share is small in the first two years and rises to 0.35 at 5 years and 0.90 (95\% interval 0.55 to 1.00) at 10 years (Supplementary Table~S12). Most late relapses of ER-negative patients therefore come from patients who were never at high risk, and not from a remainder of the high-risk group. Together these results give a simple account of the reversal. The high-risk ER-negative patients relapse early, so that few of them remain after a few years. The high-risk ER-positive patients relapse later because of the within-component effect $\beta_1$, and the late hazard of ER-negative patients is the residual hazard.

The decomposition is much less certain for ER-positive patients. The bands for $w_1(t)$ and $\pi_2(t)$ cover most of the range from 0 to 1, and the residual hazard of ER-positive patients (0.020 per year at 10 years) has an interval from 0.005 to 0.040 (Supplementary Table~S12). This is the situation described in Section~\ref{sec:ident}. Nearly all high-risk ER-negative patients relapse in the first years, which fixes the residual hazard of this group. Many high-risk ER-positive patients are still at risk at the end of follow-up, so the data determine the total hazard of ER-positive patients but not how it is split between the two components. The uncertainty about $\gamma$ in Table~\ref{tab:app} has the same source. The cure models give a much narrower answer to the same question, with a clearly positive $\gamma$ in Table~\ref{tab:app}, but this precision comes from the assumption that the residual hazard is zero, the same assumption that makes their hazard ratio keep rising. The wide bands of model~C show how much of the decomposition the data leave open.

We also adjusted for other prognostic factors, namely age, HER2 status, grade, tumor size and the number of positive lymph nodes, each entering $p(\BF z)$ and both components. Treatment variables were not included, because treatment was chosen largely according to ER status and is part of the way ER affects relapse (Supplementary Section~S3). The conclusions about ER did not change. Under model~C, $\beta_1$ for ER was $-1.11$ (95\% interval $-1.63$ to $-0.61$) and $\gamma$ for ER was 0.25 with an interval from $-1.05$ to 1.27, whereas the cure model again gave a clear effect on the mixing proportion (1.20, 95\% interval 0.63 to 2.07; Supplementary Table~S6). The additional covariates improved the fit considerably (LPML $-2837.7$ against $-2918.5$ for model~C without them; Supplementary Section~S3), but under the mixture models the hazard ratio for ER now depends on their values (Section~\ref{sec:w1}). For a patient aged 60 with a HER2-negative, 25\,mm tumor, the hazard ratio for ER rose from 0.48 at 1 year to 2.94 at 10 years when the tumor was grade~3 and node-negative, and from 0.50 to 1.78 when it was grade~2 with one to three positive nodes (Supplementary Table~S7). The Supplementary Material gives the priors, all coefficients and the hazard ratio curves for both profiles.

Finally, we checked how the results depend on choices that the data do not determine, using shorter runs of four chains with 2,000 burn-in and 2,000 retained iterations. We changed the prior for $\alpha$ to $N(0, 10^2)$ and to a standard logistic distribution, set the smoothing parameter of the low-risk baseline to $\tau_2 = 1$, and used three interior knots for the low-risk baseline. Under all these choices, $\beta_1$ for ER ranged from $-1.25$ to $-1.38$, the hazard ratio at 10 years from 2.77 to 2.92, the residual hazard of ER-negative patients at 10 years from 0.010 to 0.011 per year, and their share $\pi_2(10)$ from 0.88 to 0.94, while every interval for $\gamma$ included zero (Supplementary Table~S8). We also fitted the model with $\beta_2 = 0$. Here $\beta_2$ is the log hazard ratio for ER within the low-risk component, so this restriction means that ER-positive and ER-negative patients in the low-risk component have the same residual hazard. This restriction left the LPML essentially unchanged (differences below 1.5) but moved $\gamma$ upward. In the adjusted model, $\gamma$ became 0.69 with an interval from 0.13 to 1.39 that excludes zero (Supplementary Section~S4). As explained in Section~\ref{sec:ident}, the information about $\gamma$ then comes from the restriction and not from the data, and we report this fit only as a sensitivity analysis. The Supplementary Material gives the full results of these analyses and an exploratory analysis of ER by tumor grade.

In summary, the METABRIC data clearly support a hazard ratio for ER that reverses and then levels off at about 2.5 to 3, a residual hazard of about 1.0 per 100 person-years for ER-negative patients, and a within-component effect of ER that delays relapse. They do not determine whether ER status also changes the mixing proportion. The cure models answer this question with confidence, but only because they assume that the residual hazard is zero, and the same assumption produces a hazard ratio that keeps rising.

\subsection{Rotterdam tumor bank}\label{sec:app-rotterdam}

The Rotterdam tumor bank contains 2,982 patients who had surgery for primary breast cancer between 1978 and 1993.\cite{Royston2013} There were 1,518 relapses, 1,149 among the 2,278 ER-positive and 369 among the 704 ER-negative patients. We use the same setting as in the main METABRIC analysis, with ER status as the only covariate (positive when the ER level is at least 10\,fmol/mg), and ask whether the main findings replicate in an independent cohort.

Three differences between the cohorts matter for the comparison. First, the event is relapse only, and deaths without relapse are censored, whereas the METABRIC event also includes death from breast cancer. Second, follow-up is shorter. The median follow-up is 8.9 years, and at 12 years only 56 ER-negative and 115 ER-positive patients remain at risk, so we report the hazard ratio up to 12 years (Supplementary Tables~S9 and~S10). Third, adjuvant treatment was rare. Only 12\% of the ER-positive patients received endocrine therapy and 19\% received chemotherapy, compared with 72\% and 11\% in METABRIC (Supplementary Table~S9).

The data show the same reversal as in METABRIC (Figure~\ref{fig:app-km}, right). ER-negative patients relapse at 17.4 per 100 person-years in the first 2 years and at 3.3 to 3.6 per 100 person-years between 5 and 12 years, while ER-positive patients relapse at 6.0 to 10.0 per 100 person-years throughout the first 12 years (Supplementary Table~S10). The Kaplan--Meier curves cross at about 9 to 10 years, earlier than in METABRIC because the early difference between the groups is smaller.

The lower part of Table~\ref{tab:app} gives the results. Under model~C the hazard ratio is 0.52 at 1 year, crosses one at about 3 years (Supplementary Figure~S6), and levels off near 2, with 2.02 at 10 years and 1.97 at 12 years. Model~B and the Royston--Parmar model give almost the same values. The two cure models again give a hazard ratio that keeps rising, to 4.16 (model~A) and 4.75 (smcure) at 12 years, and models B and C have a higher LPML than model~A. Piecewise Cox estimates on short intervals, used as a reference as in Figure~\ref{fig:app-hr}, lie within the credible band of model~C for the first 7 years (Supplementary Figure~S6 and Table~S11). The estimates for 7 to 9 years (1.26, 95\% confidence interval 0.77 to 2.08) and 9 to 12 years (3.44, 1.48 to 7.96) fall below and above the band. The reference fluctuates here because few events remain, and the smooth curve of model~C passes between the two values. Model~A misses the reference more often in the first 7 years, being too high in the first year and too low between 3 and 7 years.

The ER coefficients agree with those in METABRIC where the data determine them. The within-component effect $\beta_1$ is $-1.14$ (95\% interval $-1.77$ to $-0.71$) under model~C, against $-1.36$ in METABRIC, so ER again delays relapse among high-risk patients. The residual hazard of ER-negative patients at 10 years is 0.025 per year (0.009 to 0.039; Supplementary Table~S12), somewhat below their observed relapse rate after year 5, which also includes the last high-risk patients. It is higher than in METABRIC, possibly because adjuvant treatment was less common in this older cohort, although the definitions of the event also differ. As in METABRIC, nearly all high-risk ER-negative patients have relapsed by 5 years, the proportion $w_1$ being 0.06 at 5 years and 0.01 at 10 years, and the low-risk component accounts for most of their hazard at 10 years ($\pi_2 = 0.89$, 95\% interval 0.38 to 0.99; Supplementary Figure~S7 and Table~S12). The posterior median of $\alpha$ is 1.11 (0.27 to 2.79; Table~\ref{tab:app}), again positive.

The effect of ER on the mixing proportion is again not determined by the data. Under model~C, $\gamma$ is 0.89 with an interval from $-0.18$ to 2.27, positive but including zero, and the decomposition for ER-positive patients is as uncertain as in METABRIC ($w_1(10) = 0.35$, 95\% interval 0.05 to 0.84; Supplementary Table~S12). The cure models give a clearly positive $\gamma$ (1.41 under model~A, 95\% interval 0.61 to 2.74). We again set $\beta_2 = 0$, so that ER-positive and ER-negative patients in the low-risk component have the same residual hazard. This moved $\gamma$ to 0.63 (0.07 to 1.93) under model~C and 0.77 (0.03 to 1.93) under model~B, with intervals that now exclude zero, while the LPML changed by less than 0.5 (Supplementary Table~S8). This is the same pattern as in METABRIC, so in both cohorts an effect of ER on the mixing proportion appears only when it is assumed that ER does not change the residual hazard.

The reversal of the hazard ratio in a cohort in which few patients received endocrine therapy also has a clinical implication. It argues against the explanation that the reversal arises mainly because endocrine therapy is stopped after about 5 years, although it does not rule out other mechanisms linked to ER status.

Taken together, the two cohorts give a consistent picture. A hazard ratio for ER that is below one early and then levels off above one, a within-component effect of ER that delays relapse, and a residual hazard for ER-negative patients (about 1.0 per 100 person-years in METABRIC and 2.5 per 100 person-years in Rotterdam) are found in both cohorts and are stable across the sensitivity analyses. Whether ER also changes the mixing proportion, and how the hazard of ER-positive patients splits between the two components, are not determined by either cohort. Answers to these questions depend on assumptions such as $h_2 = 0$ in the cure model or $\beta_2 = 0$. The cure models fit worse in both cohorts, and in METABRIC, where follow-up is long enough to check, the steadily rising hazard ratio implied by the cure assumption is not supported by the data.

%% =====================================================================
\section{Discussion}\label{sec:discussion}
%% =====================================================================
We proposed an $\alpha$-mixture regression model for survival data in which the low-risk component keeps a residual hazard of the same event. The residual hazard is estimated from the data, and the cure model is a special case. In the simulations the model estimated the hazard ratio at least as well as the time-varying effect models, and better than the cure models whenever a residual hazard was present. When the cure assumption was true, it lost almost nothing against the cure models (Tables~\ref{tab:sim1} to~\ref{tab:sim6}). Its main advantage is therefore not a more accurate hazard ratio. It is the separation of the population hazard into a high-risk and a low-risk component.

In both cohorts the model explains the reversal of the hazard ratio for ER in the same way. High-risk ER-negative patients relapse early. High-risk ER-positive patients relapse later, because ER lowers the hazard within the high-risk component. ER-negative patients who remain free of relapse keep a small residual hazard (Figure~\ref{fig:app-decomp} and Supplementary Figure~S7). The late hazard ratio therefore need not mean that the effect of ER changes over time. At 10 years the residual hazard of ER-negative patients was about 1.0 per 100 person-years in METABRIC and 2.5 per 100 person-years in Rotterdam (Table~\ref{tab:app}). This is of the same order as the annual relapse rates of 1.2\% to 1.3\% reported for ER-negative patients 10 to 20 years after diagnosis in the trials of the International Breast Cancer Study Group.\cite{Colleoni2016}

The data do not determine whether ER also changes how many patients relapse. In both cohorts the interval for $\gamma$ under models B and C was wide and included zero (Table~\ref{tab:app}). It excluded zero only under the restriction $\beta_2 = 0$ (Sections~\ref{sec:app-metabric} and~\ref{sec:app-rotterdam}). The clear effect found by the cure models comes from their assumption of a zero residual hazard. A model that allows a residual hazard shows how much of this separation rests on assumptions. A firmer answer would require longer follow-up or external information on the residual hazard of ER-positive patients.

Following Section~\ref{sec:ident}, we suggest reporting the hazard ratio and the population hazards first. The residual hazard and $\pi_2$ should be reported only for covariate groups in which nearly all high-risk patients have the event within follow-up. The coefficients $\BF\gamma$, the level of $p(\BF z)$ and the size of $\alpha$ should be reported together with their sensitivity to the prior and to restrictions such as $\beta_2 = 0$. In both cohorts models B and C gave nearly the same results (Table~\ref{tab:app}). Estimating $\alpha$ still matters when the proportion of high-risk patients among those still at risk increases over time (Scenario~5), and it cost little in the other scenarios. We therefore recommend model~C for the main analysis and model~B as a check.

The model has several limitations. The decomposition remained uncertain for ER-positive patients, and the size of $\alpha$ is only weakly determined. When patients differ in risk without forming two latent classes, the hazard ratio is still estimated well, but the decomposition has no clear meaning (Scenario~7, Supplementary Section~S2.5). Disagreement between chains can warn of this, but agreement does not show that the classes exist. Unobserved differences in risk within the high-risk component would bring the estimate of $\beta_1$ closer to zero.\cite{Hougaard1995,Aalen2008} Both cohorts were treated decades ago, so the level of the residual hazard may differ in patients treated today. Finally, the model implies that the hazard ratio for ER depends on other covariates such as grade. Each cohort, however, had only 3 to 5 relapses after 5 years among ER-negative patients with grade~2 tumors, too few to check this prediction (Supplementary Section~S5).

Possible extensions include a prior on the residual hazard informed by trials with very long follow-up, a frailty term within the components, shrinkage priors for models with many covariates, and competing risks. Code to fit the model is available from the repository given in Section~\ref{sec:inference}.

\bmsection*{Conflict of interest}
The authors declare no potential conflict of interests.

\bmsection*{Data availability statement}
The METABRIC clinical data are publicly available from cBioPortal (study brca\_metabric). The Rotterdam tumor bank data are available in the R package survival. R code to download the data and reproduce all analyses, figures and tables is available at \url{https://github.com/zyang1919/alpmixreg}.

\appendix
\bmsection{Proof of Proposition~\ref{prop:nesting}}\label{app:proof}
Fix a covariate vector $\BF z$ and write $p = p(\BF z) \in (0, 1)$, $H_j(t) = H_{0j}(t)\, e^{\BF\beta_j^\top \BF z}$, $h_j(t) = h_{0j}(t)\, e^{\BF\beta_j^\top \BF z}$ and $S_j(t) = \exp\{-H_j(t)\}$ for $j = 1, 2$. By \eqref{eq:baseline}, each $h_{0j}$ is continuous and nonnegative on $[0, \tau]$ and $H_{0j}(t) = \int_0^t h_{0j}(u)\, \mathrm{d}u$ is finite, so $H_j$ is continuously differentiable with $H_j' = h_j$, $H_j(0) = 0$ and $0 < S_j(t) \le 1$ for $t \in [0, \tau]$.

\textit{Proof of part (i).} Setting $\alpha = 1$ in \eqref{eq:alphamix} gives $S(t \mid \BF z) = p\, S_1(t) + (1 - p)\, S_2(t)$. To see that this is a two-class mixture, let $C \in \{1, 2\}$ be a latent class with $\Pr(C = 1 \mid \BF z) = p(\BF z)$, and suppose that, given $C = j$ and $\BF z$, the event time has hazard $h_j(t)$. By the law of total probability,
\[
\Pr(T > t \mid \BF z) = \sum_{j = 1}^{2} \Pr(C = j \mid \BF z) \Pr(T > t \mid C = j, \BF z) = p\, S_1(t) + (1 - p)\, S_2(t),
\]
which is the stated survival function. The class probability $p(\BF z)$ follows the logistic model \eqref{eq:p}, and within each class the covariates act through proportional hazards by \eqref{eq:components}.

\textit{Proof of part (ii).} Consider a sequence of low-risk baseline hazards $h_{02}^{(k)}$ of the form \eqref{eq:baseline} with $h_{02}^{(k)}(t) \to 0$ for every $t \in [0, \tau]$, while all other parameters are held fixed. We first show that the convergence is uniform. The B-spline basis functions $B_{21}, \dots, B_{2K_2}$ are linearly independent on $[0, \tau]$, so there exist points $t_1, \dots, t_{K_2}$ in $[0, \tau]$ for which the matrix $\BF M = \{B_{2m}(t_l)\}_{l, m}$ is nonsingular. The coefficient vector $\BF a_2^{(k)}$ of $h_{02}^{(k)}$ then satisfies $\BF a_2^{(k)} = \BF M^{-1} \{h_{02}^{(k)}(t_1), \dots, h_{02}^{(k)}(t_{K_2})\}^\top \to \BF 0$. Since B-splines are nonnegative and sum to at most one,
\[
\sup_{t \in [0, \tau]} h_{02}^{(k)}(t) \le \max_m a_{2m}^{(k)} \to 0,
\qquad\text{so}\qquad
\sup_{t \in [0, \tau]} H_2^{(k)}(t) \le \tau\, e^{\BF\beta_2^\top \BF z} \max_m a_{2m}^{(k)} \to 0 .
\]
With $\alpha = 1$, part (i) and the inequality $1 - e^{-x} \le x$ for $x \ge 0$ give, for every $t \in [0, \tau]$,
\[
\big| S^{(k)}(t \mid \BF z) - \{p\, S_1(t) + 1 - p\} \big| = (1 - p) \{1 - S_2^{(k)}(t)\} \le (1 - p)\, H_2^{(k)}(t),
\]
and the right-hand side tends to zero uniformly in $t$. The limit $p(\BF z)\, S_1(t \mid \BF z) + 1 - p(\BF z)$ is the survival function of the mixture cure model in which a patient is uncured with probability $p(\BF z)$, given by the logistic model \eqref{eq:p}, and an uncured patient has the proportional hazards survival function $S_1(t \mid \BF z)$.\cite{Farewell1982,Kuk1992,Sy2000}

\textit{Proof of part (iii).} For $\alpha = 0$, \eqref{eq:alphamix} is defined as the limit of $S_\alpha(t) = \{p\, S_1(t)^\alpha + (1 - p)\, S_2(t)^\alpha\}^{1/\alpha}$ as $\alpha \to 0$. Write $x_j = \log S_j(t) = -H_j(t)$, which is finite. Then
\[
\log S_\alpha(t) = \frac{\log\{p\, e^{\alpha x_1} + (1 - p)\, e^{\alpha x_2}\}}{\alpha}.
\]
The numerator and the denominator both tend to zero as $\alpha \to 0$, and the derivative of the numerator with respect to $\alpha$ is $\{p\, x_1 e^{\alpha x_1} + (1 - p)\, x_2 e^{\alpha x_2}\} / \{p\, e^{\alpha x_1} + (1 - p)\, e^{\alpha x_2}\}$, which tends to $p\, x_1 + (1 - p)\, x_2$. By l'H\^opital's rule,
\[
\lim_{\alpha \to 0} \log S_\alpha(t) = p\, x_1 + (1 - p)\, x_2,
\qquad\text{that is,}\qquad
-\log S(t \mid \BF z) = p\, H_1(t) + (1 - p)\, H_2(t),
\]
so that $S(t \mid \BF z) = S_1(t)^{p}\, S_2(t)^{1 - p}$ as in Section~\ref{sec:model}. The right-hand side is continuously differentiable in $t$, and $p$ does not depend on $t$. Hence
\[
h(t \mid \BF z) = -\frac{\mathrm{d}}{\mathrm{d}t} \log S(t \mid \BF z) = p\, h_1(t) + (1 - p)\, h_2(t),
\]
a mixture of the component hazards with the weights $p$ and $1 - p$ for all $t$. This agrees with \eqref{eq:w1}, since $w_1(t \mid \BF z) = p\, S_1(t)^\alpha / \{p\, S_1(t)^\alpha + (1 - p)\, S_2(t)^\alpha\} \to p$ as $\alpha \to 0$.

\textit{Proof of part (iv).} If $\BF\gamma = \BF 0$, then $p(\BF z) = \operatorname{logit}^{-1}(\gamma_0) = p$ for every $\BF z$. If moreover $\BF\beta_1 = \BF\beta_2 = \BF\beta$, part (iii) gives
\[
h(t \mid \BF z) = p\, h_{01}(t)\, e^{\BF\beta^\top \BF z} + (1 - p)\, h_{02}(t)\, e^{\BF\beta^\top \BF z} = h_0(t)\, e^{\BF\beta^\top \BF z},
\qquad h_0(t) = p\, h_{01}(t) + (1 - p)\, h_{02}(t).
\]
The baseline hazard $h_0$ does not depend on $\BF z$ and is a combination of B-splines with positive coefficients $p\, a_{1m}$ and $(1 - p)\, a_{2m}$, so the model is a Cox proportional hazards model with a spline baseline hazard. \hfill $\square$

\bmsection{MCMC algorithm}\label{app:sampler}
Let $\BF\theta$ collect all parameters, with the spline coefficients on the log scale,
\[
\BF\theta = (\gamma_0, \BF\gamma, \log a_{11}, \dots, \log a_{1K_1}, \BF\beta_1, \log a_{21}, \dots, \log a_{2K_2}, \BF\beta_2, \alpha).
\]
 We sample from the posterior with an adaptive random walk Metropolis-within-Gibbs algorithm. The parameters are updated in five blocks, $\BF\theta_1 = (\gamma_0, \BF\gamma)$, $\BF\theta_2 = (\log a_{11}, \dots, \log a_{1K_1}, \BF\beta_1)$, $\BF\theta_3 = (\log a_{21}, \dots, \log a_{2K_2}, \BF\beta_2)$, $\BF\theta_4 = \alpha$ and $\BF\theta_5 = \BF\theta$. The last block updates all parameters jointly, which helps because parameters in different blocks, such as $\alpha$ and $\gamma_0$, can be strongly correlated. For block $b$ of dimension $d_b$, a proposal changes only that block, $\BF\theta_b' = \BF\theta_b + e^{\lambda_b} L_b \BF\epsilon$ with $\BF\epsilon \sim N(\BF 0, I_{d_b})$, and it is accepted with probability $\min\{1, \pi(\BF\theta')/\pi(\BF\theta)\}$, where $\pi$ is the posterior density. Proposals that violate the constraint $h_{01}(t) \ge h_{02}(t)$ on the grid have zero prior density and are rejected.

\noindent\textbf{Step 1: Initialization}
\begin{itemize}
\item Set the hyperparameters of the prior distributions as in Section~\ref{sec:inference}.
\item Set $\alpha^{(0)}$ to the starting value of the chain, which is $-1$, 0, 1 or 2 in the applications and 0 or 1 in the simulations.
\item Set $\BF\beta_1^{(0)} = \BF\beta_2^{(0)} = \BF 0$, and draw each element of $(\gamma_0^{(0)}, \BF\gamma^{(0)})$ from $N(0, 0.3^2)$.
\item Set $\log a_{1m}^{(0)} = r_0 + 1 + \epsilon_{1m}$ and $\log a_{2m}^{(0)} = r_0 - 2 + \epsilon_{2m}$ with $\epsilon_{jm} \sim N(0, 0.3^2)$, where $r_0$ is the logarithm of the number of events divided by the total follow-up time on the standardized time scale. Draw these values again until the constraint holds.
\item Set $L_b = 0.1\, I_{d_b}$ and $\lambda_b = 0$ for each block, or $\lambda_b = -1$ for blocks with more than eight parameters.
\end{itemize}

\noindent\textbf{Step 2: MCMC sampling}

\noindent Let $K$ denote the total number of iterations and $B$ the number of burn-in iterations. For $k = 1, 2, \dots, K$,
\begin{itemize}
\item Update $(\gamma_0, \BF\gamma)$. Generate $(\gamma_0^{(k)}, \BF\gamma^{(k)})$ from its full conditional distribution using a random walk Metropolis step with a multivariate normal proposal.
\item Update the high-risk component. Generate $(\log a_{11}^{(k)}, \dots, \log a_{1K_1}^{(k)}, \BF\beta_1^{(k)})$ from its full conditional distribution in the same way.
\item Update the low-risk component. Generate $(\log a_{21}^{(k)}, \dots, \log a_{2K_2}^{(k)}, \BF\beta_2^{(k)})$ from its full conditional distribution in the same way.
\item Update $\alpha$. Generate $\alpha^{(k)}$ from its full conditional distribution using a random walk Metropolis step with a normal proposal.
\item Update all parameters jointly. Propose a new value of $\BF\theta$ and accept it with the probability given above.
\item If $k \le B$, adapt the proposals. After each proposal in block $b$, set $\lambda_b \leftarrow \lambda_b + (A - A^\ast) \min(1, 10/\sqrt{k})$, where $A$ is one if the proposal was accepted and zero otherwise, and the target acceptance rate $A^\ast$ is 0.44 for $\alpha$ and 0.25 for the other blocks. If $k \ge 400$ and $k$ is a multiple of 200, set $L_b$ to the Cholesky factor of $2.38^2 d_b^{-1} \hat\Sigma_b + 10^{-6} I_{d_b}$, where $\hat\Sigma_b$ is the empirical covariance of block $b$ over the draws from iteration $\lfloor k/2 \rfloor$ to $k$.
\item If $k > B$, keep $\lambda_b$ and $L_b$ fixed and store $\BF\theta^{(k)}$. The stored draws then come from a Markov chain with the posterior as its stationary distribution.
\end{itemize}

\noindent\textbf{Step 3: Posterior inference}
\begin{itemize}
\item Discard the burn-in draws and combine the chains. The applications use four chains with $B = 10{,}000$ and $K = 20{,}000$, and the simulations use two chains with $B = 2{,}000$ and $K = 4{,}000$.
\item Compute the derived quantities of Section~\ref{sec:w1} on a grid of time points for each of a thinned set of stored draws, and summarize them by the posterior median and the 2.5\% and 97.5\% posterior quantiles.
\item Compute the LPML from the stored draws (Section~\ref{sec:inference}). Convergence diagnostics are reported in Supplementary Section~S1.
\end{itemize}

\clearpage
\setcounter{section}{0}\setcounter{table}{0}\setcounter{figure}{0}\setcounter{equation}{0}
\renewcommand{\thetable}{S\arabic{table}}
\renewcommand{\thefigure}{S\arabic{figure}}
\renewcommand{\thesection}{S\arabic{section}}
\renewcommand{\theequation}{S\arabic{equation}}
\makeatletter\def\Hy@chapapp{supplement}\makeatother
\renewcommand{\theHsection}{S\arabic{section}}\renewcommand{\theHtable}{S\arabic{table}}\renewcommand{\theHfigure}{S\arabic{figure}}\renewcommand{\theHequation}{S\arabic{equation}}\renewcommand{\theHsubsection}{S\arabic{section}.\arabic{subsection}}
\begin{center}{\Large Supplementary Material for ``Alpha-mixture regression as a generalization of the mixture cure model with a residual hazard''}\end{center}
\vspace{1em}

\noindent This supplement contains S1 convergence diagnostics, S2 additional simulation results, S3 the adjusted analysis of METABRIC, S4 sensitivity analyses, S5 an exploratory analysis of ER by tumor grade, S6 additional figures for the Rotterdam cohort, and S7 data summaries and the decomposition for the applications. Section, equation, table and figure numbers without the prefix S refer to the main paper.

\section{Convergence diagnostics}\label{supp:conv}

Table~\ref{tab:supp-conv} gives the potential scale reduction factor $\hat R$ and the effective sample size of the ER coefficients and of $\alpha$ under model~C in the applications, computed from the retained draws of the four chains. All values of $\hat R$ are at most 1.08.

\begin{table*}[!b]%
\caption{Convergence of model~C in the applications: $\hat R$ / effective sample size for the ER coefficients and $\alpha$. The number of chains and of retained draws per chain is given in parentheses.\label{tab:supp-conv}}
\begin{adjustbox}{max width=\textwidth,max totalheight=0.85\textheight,center}
\begin{tabular}{@{}lllll@{}}\toprule
\textbf{Fit} & $\gamma_{\rm ER}$ & $\beta_{1,\rm ER}$ & $\beta_{2,\rm ER}$ & $\alpha$ \\
\midrule
METABRIC, ER only (4 $\times$ 10000) & 1.05 / 332 & 1.05 / 408 & 1.03 / 505 & 1.02 / 286 \\
METABRIC, adjusted (4 $\times$ 10000) & 1.03 / 150 & 1.02 / 244 & 1.04 / 265 & 1.08 / 124 \\
Rotterdam, ER only (4 $\times$ 10000) & 1.02 / 318 & 1.00 / 219 & 1.00 / 511 & 1.00 / 155 \\
\bottomrule
\end{tabular}
\end{adjustbox}
\end{table*}

\section{Additional simulation results}\label{supp:sim}

\subsection{Hazard ratio criteria for all scenarios}

Table~\ref{tab:supp-sim} gives the integrated absolute bias (IAB), the root integrated mean squared error (IRMSE) and the average coverage of 95\% intervals for $\log \mathrm{HR}(t)$, for all seven scenarios and all methods. The grid runs from 0.25 to 15 years, except in Scenario~1 (to 8 years) and Scenario~5 (to 5 years), as in Section~3. For models A, B and C the estimate is the posterior median.

\begin{table}%
\caption{IAB, IRMSE and average coverage of 95\% intervals for $\log \mathrm{HR}(t)$ (100 replicates per scenario). No intervals are available for smcure.\label{tab:supp-sim}}
\begin{adjustbox}{max width=\textwidth,max totalheight=0.85\textheight,center}
\begin{tabular}{@{}llrrr@{}}\toprule
\textbf{Scenario} & \textbf{Method} & \textbf{IAB} & \textbf{IRMSE} & \textbf{Coverage} \\
\midrule
1 & C & 0.15 & 0.40 & 0.92 \\
 & B & 0.15 & 0.41 & 0.92 \\
 & A & 0.04 & 0.40 & 0.94 \\
 & smcure & 0.06 & 0.46 & -- \\
 & RP & 0.52 & 0.77 & 0.55 \\
 & PW Cox & 0.61 & 2.25 & 0.59 \\
 & tt-Cox & 0.96 & 1.31 & 0.24 \\
\midrule
2 & C & 0.07 & 0.21 & 0.94 \\
 & B & 0.07 & 0.22 & 0.93 \\
 & A & 0.51 & 0.61 & 0.28 \\
 & smcure & 0.56 & 0.66 & -- \\
 & RP & 0.24 & 0.34 & 0.65 \\
 & PW Cox & 0.17 & 0.37 & 0.81 \\
 & tt-Cox & 0.40 & 0.48 & 0.34 \\
\midrule
3 & C & 0.07 & 0.21 & 0.95 \\
 & B & 0.08 & 0.22 & 0.94 \\
 & A & 0.50 & 0.60 & 0.26 \\
 & smcure & 0.49 & 0.58 & -- \\
 & RP & 0.28 & 0.37 & 0.60 \\
 & PW Cox & 0.17 & 0.37 & 0.81 \\
 & tt-Cox & 0.45 & 0.54 & 0.27 \\
\midrule
4 & C & 0.05 & 0.20 & 0.94 \\
 & B & 0.06 & 0.20 & 0.95 \\
 & A & 0.28 & 0.40 & 0.58 \\
 & smcure & 0.27 & 0.40 & -- \\
 & RP & 0.17 & 0.29 & 0.80 \\
 & PW Cox & 0.13 & 0.37 & 0.84 \\
 & tt-Cox & 0.35 & 0.44 & 0.44 \\
\midrule
5 & C & 0.04 & 0.11 & 0.93 \\
 & B & 0.15 & 0.19 & 0.55 \\
 & A & 0.16 & 0.20 & 0.44 \\
 & smcure & 0.15 & 0.19 & -- \\
 & RP & 0.02 & 0.13 & 0.95 \\
 & PW Cox & 0.06 & 0.14 & 0.89 \\
 & tt-Cox & 0.04 & 0.12 & 0.91 \\
\midrule
6 & C & 0.06 & 0.21 & 0.94 \\
 & B & 0.07 & 0.21 & 0.93 \\
 & A & 0.34 & 0.42 & 0.39 \\
 & smcure & 0.41 & 0.50 & -- \\
 & RP & 0.08 & 0.23 & 0.90 \\
 & PW Cox & 0.14 & 0.36 & 0.83 \\
 & tt-Cox & 0.27 & 0.41 & 0.49 \\
\midrule
7 & C & 0.05 & 0.16 & 0.94 \\
 & B & 0.10 & 0.20 & 0.85 \\
 & A & 0.55 & 0.63 & 0.12 \\
 & smcure & 0.52 & 0.59 & -- \\
 & RP & 0.04 & 0.15 & 0.93 \\
 & PW Cox & 0.17 & 0.28 & 0.78 \\
 & tt-Cox & 0.31 & 0.39 & 0.33 \\
\bottomrule
\end{tabular}
\end{adjustbox}
\end{table}

\begin{table*}%
\caption{True hazard ratio $\mathrm{HR}(t)$, computed from the generating models, and average estimate over 100 replicates at selected times $t$ (years). For models A, B and C the estimate is the posterior median. The coverage of the 95\% interval at that time is given in parentheses. No intervals are available for smcure.\label{tab:supp-hrtimes}}
\begin{adjustbox}{max width=\textwidth,max totalheight=0.85\textheight,center}
\begin{tabular}{@{}llrrrrrrrr@{}}\toprule
\textbf{Scenario} & $t$ & \textbf{True} & \textbf{C} & \textbf{B} & \textbf{A} & \textbf{smcure} & \textbf{RP} & \textbf{PW Cox} & \textbf{tt-Cox} \\
\midrule
1 & 1 & 0.23 & 0.24 (0.94) & 0.24 (0.96) & 0.24 (0.94) & 0.23 & 0.18 (0.76) & 0.25 (0.97) & 0.20 (0.86) \\
 & 2 & 0.35 & 0.35 (0.94) & 0.36 (0.94) & 0.36 (0.93) & 0.35 & 0.46 (0.55) & 0.25 (0.60) & 0.58 (0.05) \\
 & 5 & 3.61 & 4.18 (0.98) & 4.05 (0.97) & 3.98 (0.97) & 4.08 & 2.68 (0.62) & 0.81 (0.00) & 2.43 (0.34) \\
\midrule
2 & 1 & 0.31 & 0.33 (0.95) & 0.33 (0.98) & 0.53 (0.00) & 0.63 & 0.29 (0.93) & 0.34 (0.95) & 0.43 (0.41) \\
 & 5 & 2.12 & 2.03 (0.91) & 1.99 (0.91) & 0.91 (0.00) & 0.87 & 1.76 (0.70) & 0.84 (0.00) & 1.14 (0.00) \\
 & 10 & 2.16 & 2.21 (0.95) & 2.20 (0.94) & 1.61 (0.53) & 1.35 & 1.85 (0.76) & 2.46 (0.96) & 1.74 (0.60) \\
\midrule
3 & 1 & 0.61 & 0.62 (0.95) & 0.62 (0.95) & 0.86 (0.14) & 0.95 & 0.59 (0.94) & 0.65 (0.96) & 0.78 (0.45) \\
 & 5 & 3.12 & 2.85 (0.91) & 2.78 (0.90) & 1.30 (0.00) & 1.27 & 1.97 (0.14) & 1.41 (0.01) & 1.47 (0.00) \\
 & 10 & 1.54 & 1.72 (0.97) & 1.75 (0.94) & 1.90 (0.79) & 1.70 & 1.68 (0.96) & 1.76 (0.93) & 1.95 (0.67) \\
\midrule
4 & 1 & 0.81 & 0.82 (0.96) & 0.82 (0.95) & 1.10 (0.30) & 1.13 & 0.93 (0.90) & 0.84 (0.95) & 0.98 (0.67) \\
 & 5 & 1.39 & 1.49 (0.96) & 1.50 (0.97) & 1.14 (0.46) & 1.15 & 2.12 (0.56) & 2.42 (0.40) & 1.24 (0.85) \\
 & 10 & 1.00 & 1.04 (0.93) & 1.04 (0.96) & 1.17 (0.76) & 1.16 & 1.01 (0.94) & 1.03 (0.95) & 1.37 (0.46) \\
\midrule
5 & 1 & 0.44 & 0.42 (0.92) & 0.36 (0.36) & 0.36 (0.19) & 0.35 & 0.43 (0.95) & 0.42 (0.91) & 0.41 (0.89) \\
 & 2 & 0.36 & 0.36 (0.97) & 0.35 (0.94) & 0.36 (0.93) & 0.35 & 0.36 (0.95) & 0.42 (0.72) & 0.36 (0.94) \\
 & 5 & 0.31 & 0.33 (0.90) & 0.38 (0.28) & 0.38 (0.24) & 0.35 & 0.31 (0.93) & 0.32 (0.93) & 0.30 (0.94) \\
\midrule
6 & 1 & 0.30 & 0.34 (0.88) & 0.33 (0.92) & 0.46 (0.06) & 0.54 & 0.29 (0.94) & 0.35 (0.89) & 0.34 (0.81) \\
 & 5 & 1.19 & 1.13 (0.93) & 1.12 (0.94) & 0.75 (0.00) & 0.72 & 1.19 (0.95) & 0.59 (0.01) & 0.90 (0.19) \\
 & 10 & 1.78 & 1.83 (0.98) & 1.83 (0.96) & 1.24 (0.38) & 1.06 & 1.61 (0.87) & 2.05 (0.96) & 1.38 (0.54) \\
\bottomrule
\end{tabular}
\end{adjustbox}
\end{table*}

Table~\ref{tab:supp-hrtimes} gives the true hazard ratio and its average estimate at selected times, for Scenarios 1 to 6 and all methods. The true values are computed from the generating models. The times are 1, 5 and 10 years, except in Scenarios 1 and 5, where they are 1, 2 and 5 years. In Scenario~1 the hazard ratio becomes extreme toward the end of its grid at 8 years, and averages over replicates there are dominated by a few unstable estimates.

\clearpage
\subsection{Mixing proportion and mixing power}

Table~\ref{tab:supp-p0} gives the estimated mixing proportion $p(0)$ of the high-risk component for $z = 0$ in Scenarios 1 to 6, and the estimated mixing power $\alpha$ under model~C. The true value of $p(0)$ is 0.40 in every scenario. As discussed in Section~2.4, the level of $p(\BF z)$ is only weakly identified when $\alpha$ is estimated, and model~C overestimates it in Scenarios 1, 2, 3 and 6. In these scenarios the true value of $\alpha$ is one, and the average posterior median of $\alpha$ lies between 1.37 and 1.70. A larger $\alpha$ is offset by a larger $\gamma_0$, which raises $p(0)$. The values for Scenarios 4 and 5 repeat those of Table~4 of the main text. The table also gives the mean width of the 95\% credible intervals for $\gamma$ and $\beta_1$ under models A, B and C, which the main text uses to compare the precision of the models.

\begin{table*}%
\caption{Estimated mixing proportion $p(0)$ (true value 0.40), mixing power $\alpha$, and mean width of the 95\% credible intervals for $\gamma$ and $\beta_1$ (100 replicates per scenario). For models A, B and C each entry gives the average posterior median and, in parentheses, the coverage of the 95\% credible interval. For smcure it gives the average point estimate. Models A and B fix $\alpha$ at one.\label{tab:supp-p0}}
\begin{adjustbox}{max width=\textwidth,max totalheight=0.85\textheight,center}
\begin{tabular}{@{}lrrrrrr@{}}\toprule
\textbf{Method} & \textbf{Scenario 1} & \textbf{Scenario 2} & \textbf{Scenario 3} & \textbf{Scenario 4} & \textbf{Scenario 5} & \textbf{Scenario 6} \\
\midrule
\multicolumn{7}{@{}l}{\textit{Mixing proportion $p(0)$}} \\
C      & 0.57 (0.94) & 0.57 (0.96) & 0.55 (0.99) & 0.31 (1.00) & 0.49 (0.97) & 0.52 (0.99) \\
B      & 0.40 (0.97) & 0.40 (0.97) & 0.41 (0.98) & 0.18 (0.15) & 0.99 (0.00) & 0.43 (0.92) \\
A      & 0.40 (0.94) & 0.62 (0.00) & 0.63 (0.00) & 0.64 (0.07) & 1.00 (0.00) & 0.62 (0.00) \\
smcure & 0.40        & 0.59        & 0.59        & 0.44        & 1.00        & 0.60        \\
\midrule
\multicolumn{7}{@{}l}{\textit{Mixing power $\alpha$}} \\
True value & 1 & 1 & 1 & 3 & $-1$ & 1 \\
C      & 1.70 (0.93) & 1.67 (0.97) & 1.54 (1.00) & 1.97 (1.00) & $-0.80$ (0.97) & 1.37 (1.00) \\
\midrule
\multicolumn{7}{@{}l}{\textit{Mean width of the 95\% credible interval for $\gamma$}} \\
C      & 0.94 & 2.48 & 1.46 & 1.57 & 3.04 & 2.73 \\
B      & 0.78 & 2.19 & 1.23 & 1.47 & 4.00 & 2.60 \\
A      & 0.73 & 2.32 & 1.95 & 2.55 & 3.20 & 2.39 \\
\midrule
\multicolumn{7}{@{}l}{\textit{Mean width of the 95\% credible interval for $\beta_1$}} \\
C      & 0.64 & 1.06 & 0.74 & 1.14 & 0.81 & 1.37 \\
B      & 0.62 & 1.10 & 0.66 & 1.18 & 0.35 & 1.49 \\
A      & 0.60 & 0.61 & 0.59 & 0.90 & 0.29 & 0.68 \\
\bottomrule
\end{tabular}
\end{adjustbox}
\end{table*}

\subsection{Hazard ratio curves in Scenario 2}

\begin{figure*}[!t]
\centering
\includegraphics[width=\textwidth]{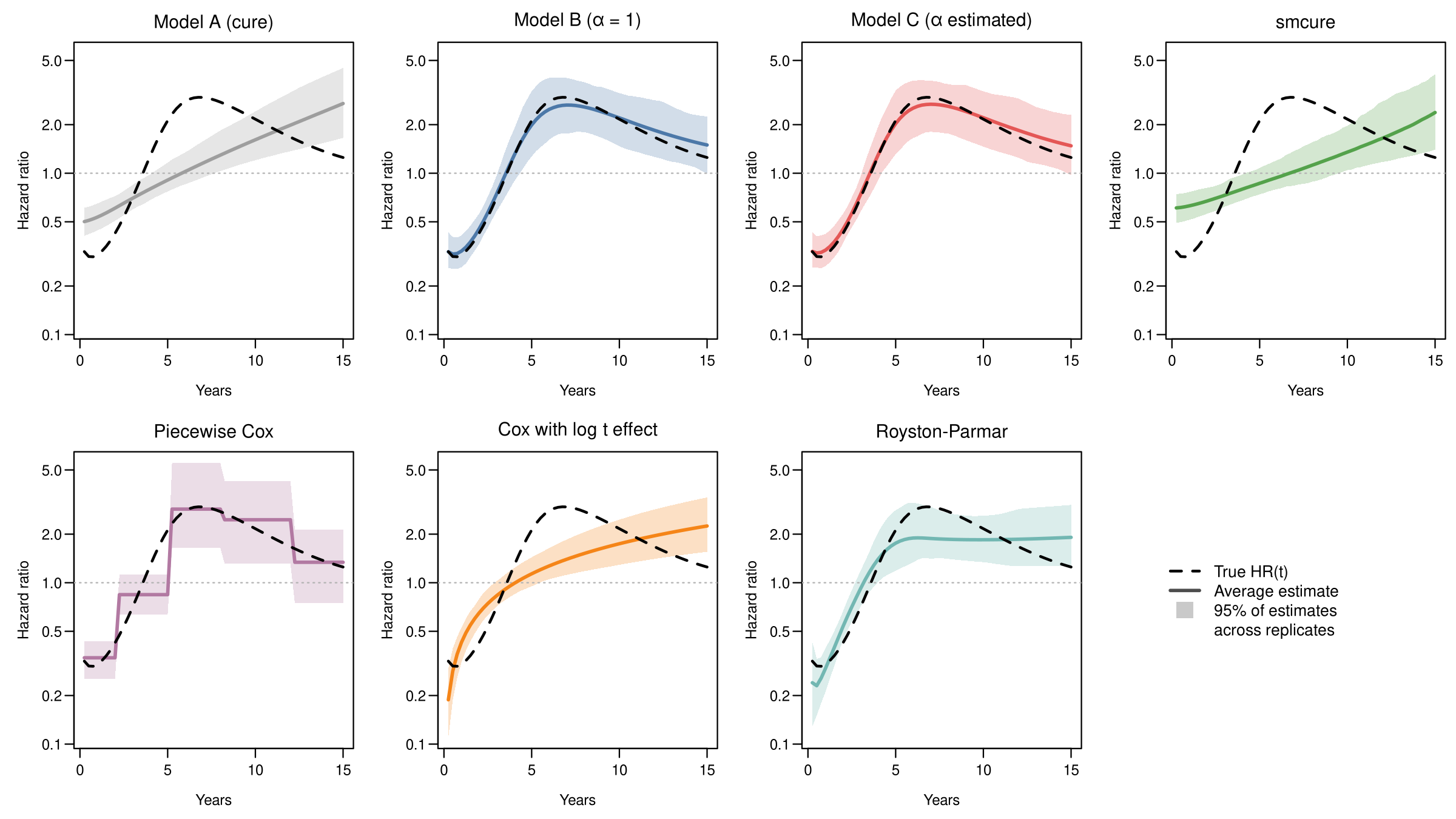}
\caption{Estimated hazard ratio curves in Scenario~2, presented as in Figure~1 of the main text. The dashed line is the true $\mathrm{HR}(t)$, the solid line is the average of the estimates over the 100 replicates, and the band contains 95\% of the estimates. The vertical axis is on the log scale.\label{fig:supp-sim2}}
\end{figure*}

Figure~\ref{fig:supp-sim2} shows the estimated hazard ratio curves in Scenario~2, presented as in Figure~1 of the main text for Scenario~3. The results are similar to those for Scenario~3. Models B and C follow the true curve. The cure models miss the return of the hazard ratio toward one, and the time-varying effect models are limited by the shapes they allow.

\subsection{Information about \texorpdfstring{$\alpha$}{alpha} in Scenario 4}

In Scenario~4 the true value of $\alpha$ is 3, and the average posterior median under model~C is 1.97 (Table~4 of the main text). To see whether this reflects the data or the prior, we reanalyzed the first 10 replicates in two ways, with the same MCMC settings as in the simulation study.

First, we fitted the model with $\alpha$ fixed at 0.5, 1, 2, 3, 4 and 6 and recorded the largest log-likelihood reached by the MCMC draws. This gives an approximate profile likelihood for $\alpha$. Table~\ref{tab:supp-alpha}(a) gives its average over the 10 replicates, relative to the best value of $\alpha$ in each replicate. Between $\alpha = 1$ and $\alpha = 6$ the profile changes by less than one unit, and the value of $\alpha$ with the largest log-likelihood ranged from 1 to 6 across the replicates.

Second, we refitted model~C with the wide prior $N(0, 10^2)$ for $\alpha$ instead of $N(0.5, 1.5^2)$. Table~\ref{tab:supp-alpha}(b) shows that the average posterior median of $\alpha$ moved from 2.0 to 6.5, and the average width of the 95\% credible interval from 3.5 to 12.6. The data therefore carry little information about the size of $\alpha$, and its posterior follows the prior. The value 2.0 refers to these 10 replicates and differs slightly from the average of 1.97 over all 100 replicates.

\begin{table}[!t]%
\caption{Information about $\alpha$ in Scenario~4 (true $\alpha = 3$), first 10 replicates. (a) Approximate profile log-likelihood, averaged over replicates and given relative to the best value of $\alpha$ in each replicate. (b) Posterior of $\alpha$ under model~C with two priors, averaged over replicates.\label{tab:supp-alpha}}
\begin{adjustbox}{max width=\textwidth,max totalheight=0.85\textheight,center}
\begin{tabular}{@{}lrrrrrr@{}}\toprule
\multicolumn{7}{@{}l}{\textit{(a) Profile log-likelihood}} \\
$\alpha$ & 0.5 & 1 & 2 & 3 & 4 & 6 \\
Log-likelihood & $-0.86$ & $-0.41$ & $-0.36$ & $-0.54$ & $-0.44$ & $-0.27$ \\
\midrule
\multicolumn{7}{@{}l}{\textit{(b) Posterior of $\alpha$}} \\
Prior & \multicolumn{3}{r}{Posterior median} & \multicolumn{3}{r}{Interval width} \\
$N(0.5, 1.5^2)$ & \multicolumn{3}{r}{2.0} & \multicolumn{3}{r}{3.5} \\
$N(0, 10^2)$ & \multicolumn{3}{r}{6.5} & \multicolumn{3}{r}{12.6} \\
\bottomrule
\end{tabular}
\end{adjustbox}
\end{table}

\subsection{Scenario 7, no latent classes}

Scenario~7 asks what happens when the data have no latent class structure. Survival times were generated without latent classes, with a constant hazard of 0.08 per year for $z = 0$ and a hazard ratio $\mathrm{HR}(t) = \exp(-1 + 0.2t)$ for $z = 1$, and with the same sample size, covariate and censoring as in the other scenarios. The parameters $\gamma$, $\beta_1$, $\alpha$ and $p(z)$ have no true value in this scenario, so only the hazard ratio can be evaluated.

\begin{figure*}[!t]
\centering
\includegraphics[width=\textwidth]{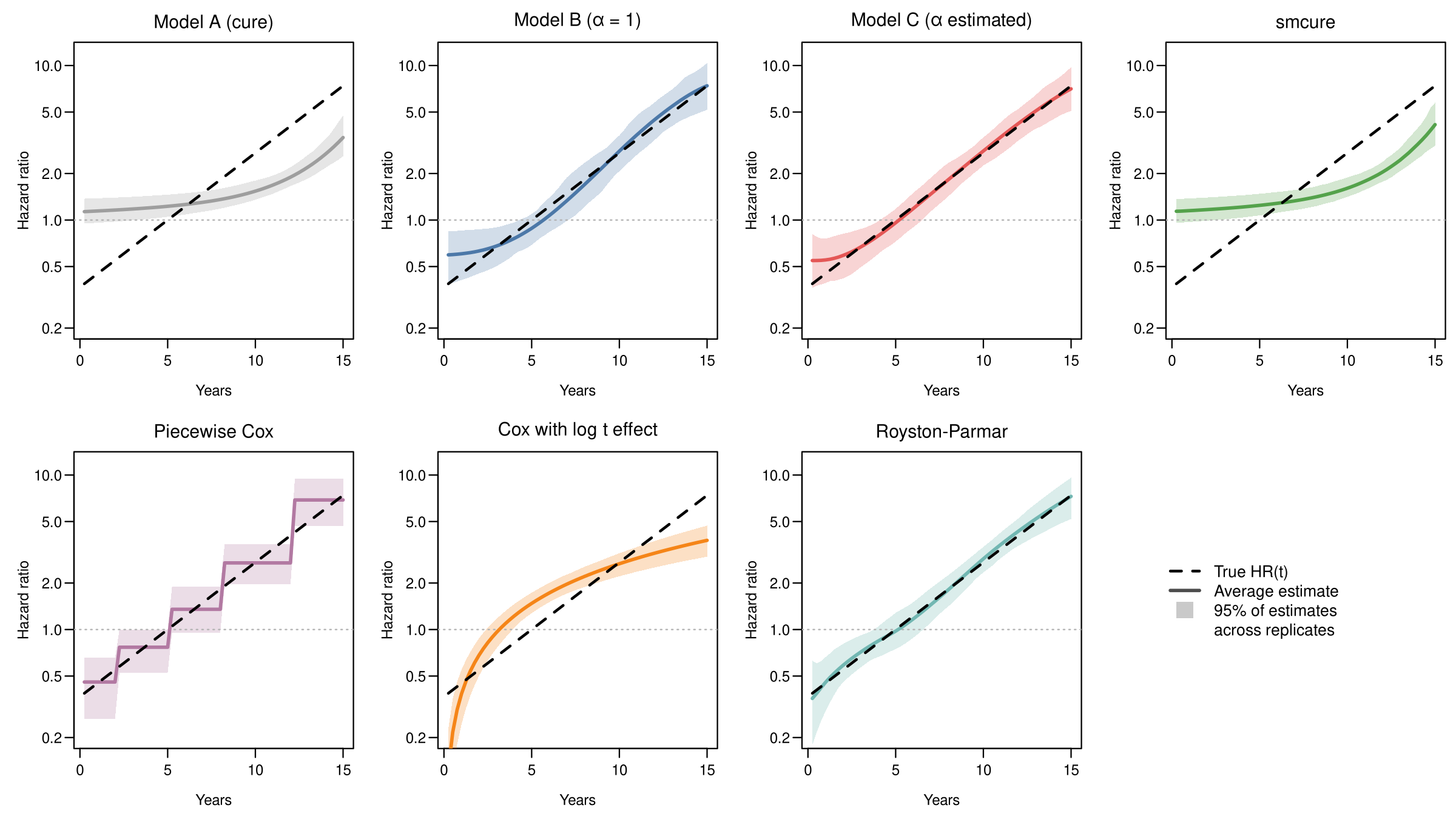}
\caption{Estimated hazard ratio curves in Scenario~7 (no latent classes), presented as in Figures~1 and~2.\label{fig:supp-sim7}}
\end{figure*}

The hazard ratio is still estimated well by model~C (IRMSE 0.16, average coverage 0.94) and by the Royston--Parmar model (IRMSE 0.15, coverage 0.93), which suits this smooth curve best (Figure~\ref{fig:supp-sim7}). Model~B is less accurate (IRMSE 0.20, coverage 0.85), and the cure models fail (IRMSE 0.59 and 0.63). The mixture models do produce a decomposition, but it has no meaning here. Models A and B report it with confidence, since the 95\% interval for $\gamma$ excluded zero in all replicates. Under model~C it excluded zero in only 22\% of the replicates, and the chains often disagreed. The two chains of model~C gave posterior medians of $\gamma$ with opposite signs in 61\% of the replicates and medians of $\alpha$ that differed by more than one in 64\%, against at most 3\% and 10\% in Scenarios 1 to 6. Disagreement of this kind between chains started at different values of $\alpha$ is therefore a warning that the latent class interpretation may not be supported by the data, although the hazard ratio itself remains reliable.

\section{Adjusted analysis of the METABRIC cohort}\label{supp:adjusted}

\subsection{Covariates, priors and fitting}

The adjusted analysis uses the same 1,814 patients and 737 events as the main analysis. The covariates are ER status (positive against negative), age (per 10 years, centered at 60 years), HER2 status (positive against negative), grade (two indicators for grade 2 and grade 3, with grade 1 as reference), tumor size (per 10\,mm, centered at 25\,mm) and the number of positive lymph nodes (three indicators for 1--3, 4--9 and 10 or more, with none as reference). The set was fixed before any model was fitted, and no variable selection was done. Every covariate enters the mixing proportion $p(\BF z)$ and the hazards of both components, so each model has nine coefficients in each of $\BF\gamma$, $\BF\beta_1$ and $\BF\beta_2$. Treatment variables were not included. Treatment was chosen largely according to ER status. Endocrine therapy was given to 72\% of ER-positive and 29\% of ER-negative patients, and chemotherapy to 55\% of ER-negative and 11\% of ER-positive patients (Table~\ref{tab:supp-cohort}). Part of the effect of ER on relapse therefore acts through the treatment that patients received. Adjusting for treatment would remove this part and compare patients who received the same treatment, although in practice treatment follows ER status.

With 27 regression coefficients, we used a $N(0, 0.5^2)$ prior for the coefficients of all covariates other than ER, and kept the $N(0, 1)$ prior of Section~2.5 for the three ER coefficients and $N(0, 1.5^2)$ for $\gamma_0$. All other priors are as in Section~2.5. A sensitivity analysis with $N(0, 1)$ priors for all coefficients is reported below. Each Bayesian model was run with four chains of 10,000 burn-in and 10,000 retained iterations, with the chains of model~C started at $\alpha = -1$, 0, 1 and 2. The comparators were smcure with the same covariates in both parts, and three time-varying effect models, in which the effect of ER changes over time and the other covariates have proportional hazards (a piecewise Cox model, a Cox model with a $\log t$ effect of ER and a Royston--Parmar model).

\subsection{Coefficients}

Table~\ref{tab:supp-coef} gives the posterior median and 95\% credible interval of every coefficient under models A, B and C, and the point estimates of smcure. The ER coefficients are discussed in Section~4.1 of the paper. Under model~C, $\beta_1$ for ER was $-1.11$ ($-1.63$ to $-0.61$) and $\gamma$ for ER was 0.25 ($-1.05$ to 1.27), while the cure models gave $\gamma = 1.20$ (model~A, 0.63 to 2.07) and 1.15 (smcure).

The other covariates mainly affected the mixing proportion. Under model~C, larger tumors and four or more positive nodes increased the mixing proportion, with log odds ratios of 0.26 per 10\,mm (0.07 to 0.62), 0.85 for 4--9 nodes (0.11 to 1.52) and 1.31 for 10 or more nodes (0.64 to 1.97). Ten or more positive nodes also increased the hazard within the high-risk component ($\beta_1 = 0.50$, 0.01 to 0.91). Grade~3 had a positive coefficient in the high-risk component (0.51), but its interval included zero ($-0.11$ to 1.05). None of the coefficients of the low-risk component had an interval that excluded zero, which is expected since that component contributes few events. The cure model gives a similar picture for the mixing proportion, but it finds clear within-component effects of HER2 status, grade~3, tumor size and four or more nodes, since it must attribute all late relapses to the high-risk component.

The four chains of model~C agreed for the ER coefficients, with chain medians of $\gamma$ between 0.08 and 0.38 and of $\beta_1$ between $-1.15$ and $-1.05$. The posterior median of $\alpha$ was 1.26 (0.37 to 3.27). With $N(0, 1)$ priors for all coefficients, $\beta_1$ for ER was $-0.96$ ($-1.44$ to $-0.60$) and $\gamma$ for ER was 0.19 ($-0.88$ to 1.20), so the conclusions about ER did not depend on the shrinkage prior. The LPML was $-2840.5$ for model~A, $-2837.1$ for model~B, $-2837.7$ for model~C and $-2834.9$ for model~C with the wider priors. All are far above the value of $-2918.5$ for model~C with ER alone, so the additional covariates improve the fit considerably, while the differences between models B and C are within Monte Carlo error.

\begin{table*}%
\caption{METABRIC, adjusted analysis: posterior median and 95\% credible interval of the regression coefficients under models A (cure), B ($\alpha = 1$) and C ($\alpha$ estimated), and point estimates of smcure. Model~A and smcure have no low-risk hazard and therefore no $\beta_2$.\label{tab:supp-coef}}
\begin{adjustbox}{max width=\textwidth,max totalheight=0.85\textheight,center}
\begin{tabular}{@{}lllll@{}}\toprule
\textbf{Covariate} & \textbf{A} & \textbf{B} & \textbf{C} & \textbf{smcure} \\
\midrule
\multicolumn{5}{@{}l}{\textit{Probability of the high-risk component, $\gamma$ (log odds ratio)}} \\
ER positive & $1.20$ [$0.63$, $2.07$] & $0.33$ [$-0.64$, $1.32$] & $0.25$ [$-1.05$, $1.27$] & $1.15$ \\
Age (per 10 years) & $-0.05$ [$-0.20$, $0.11$] & $-0.13$ [$-0.33$, $0.05$] & $-0.16$ [$-0.42$, $0.06$] & $-0.04$ \\
HER2 positive & $0.26$ [$-0.15$, $0.68$] & $0.33$ [$-0.15$, $0.82$] & $0.36$ [$-0.16$, $0.96$] & $0.28$ \\
Grade 2 & $0.49$ [$-0.24$, $1.17$] & $0.33$ [$-0.39$, $1.04$] & $0.37$ [$-0.35$, $1.05$] & $1.20$ \\
Grade 3 & $0.04$ [$-0.68$, $0.70$] & $0.30$ [$-0.37$, $0.89$] & $0.30$ [$-0.37$, $0.97$] & $0.73$ \\
Tumor size (per 10 mm) & $0.16$ [$0.04$, $0.29$] & $0.22$ [$0.09$, $0.41$] & $0.26$ [$0.07$, $0.62$] & $0.12$ \\
1--3 positive nodes & $0.27$ [$-0.16$, $0.71$] & $0.20$ [$-0.25$, $0.65$] & $0.20$ [$-0.30$, $0.65$] & $0.61$ \\
4--9 positive nodes & $0.93$ [$0.40$, $1.49$] & $0.92$ [$0.31$, $1.49$] & $0.85$ [$0.11$, $1.52$] & $1.58$ \\
10 or more positive nodes & $1.23$ [$0.64$, $1.86$] & $1.30$ [$0.62$, $1.93$] & $1.31$ [$0.64$, $1.97$] & $2.31$ \\
\midrule
\multicolumn{5}{@{}l}{\textit{High-risk component, $\beta_1$ (log hazard ratio)}} \\
ER positive & $-1.09$ [$-1.38$, $-0.79$] & $-1.16$ [$-1.56$, $-0.68$] & $-1.11$ [$-1.63$, $-0.61$] & $-1.09$ \\
Age (per 10 years) & $-0.00$ [$-0.09$, $0.07$] & $0.02$ [$-0.09$, $0.16$] & $0.03$ [$-0.10$, $0.15$] & $-0.01$ \\
HER2 positive & $0.29$ [$0.03$, $0.54$] & $0.18$ [$-0.16$, $0.51$] & $0.18$ [$-0.17$, $0.49$] & $0.29$ \\
Grade 2 & $0.17$ [$-0.26$, $0.54$] & $-0.02$ [$-0.64$, $0.50$] & $-0.03$ [$-0.64$, $0.55$] & $-0.13$ \\
Grade 3 & $0.54$ [$0.13$, $0.91$] & $0.51$ [$-0.10$, $1.04$] & $0.51$ [$-0.11$, $1.05$] & $0.27$ \\
Tumor size (per 10 mm) & $0.10$ [$0.05$, $0.15$] & $0.06$ [$-0.05$, $0.13$] & $0.07$ [$-0.02$, $0.13$] & $0.10$ \\
1--3 positive nodes & $0.14$ [$-0.12$, $0.38$] & $0.06$ [$-0.32$, $0.40$] & $0.05$ [$-0.30$, $0.41$] & $-0.01$ \\
4--9 positive nodes & $0.45$ [$0.13$, $0.76$] & $0.19$ [$-0.22$, $0.61$] & $0.20$ [$-0.22$, $0.62$] & $0.27$ \\
10 or more positive nodes & $0.73$ [$0.38$, $1.05$] & $0.50$ [$0.04$, $0.94$] & $0.50$ [$0.01$, $0.91$] & $0.59$ \\
\midrule
\multicolumn{5}{@{}l}{\textit{Low-risk component, $\beta_2$ (log hazard ratio)}} \\
ER positive & -- & $0.54$ [$-0.74$, $1.56$] & $0.57$ [$-0.95$, $1.50$] & -- \\
Age (per 10 years) & -- & $0.13$ [$-0.19$, $0.48$] & $0.12$ [$-0.22$, $0.53$] & -- \\
HER2 positive & -- & $0.36$ [$-0.54$, $1.02$] & $0.31$ [$-0.56$, $0.96$] & -- \\
Grade 2 & -- & $0.37$ [$-0.39$, $0.99$] & $0.39$ [$-0.37$, $1.05$] & -- \\
Grade 3 & -- & $0.14$ [$-0.80$, $0.77$] & $0.21$ [$-0.61$, $0.82$] & -- \\
Tumor size (per 10 mm) & -- & $0.06$ [$-0.21$, $0.22$] & $0.04$ [$-0.28$, $0.22$] & -- \\
1--3 positive nodes & -- & $0.27$ [$-0.39$, $0.82$] & $0.27$ [$-0.44$, $0.78$] & -- \\
4--9 positive nodes & -- & $0.55$ [$-0.54$, $1.19$] & $0.68$ [$-0.60$, $1.33$] & -- \\
10 or more positive nodes & -- & $0.62$ [$-0.60$, $1.51$] & $0.70$ [$-0.53$, $1.61$] & -- \\
\bottomrule
\end{tabular}
\end{adjustbox}
\end{table*}

\subsection{Hazard ratio for ER}

Under the mixture models the hazard ratio for ER depends on the values of the other covariates (Section~2.3), so it has to be reported for specific covariate patterns. We use two profiles for a patient aged 60 with a HER2-negative, 25\,mm tumor. Profile~1 has a grade~3, node-negative tumor, and profile~2 a grade~2 tumor with one to three positive nodes. Table~\ref{tab:supp-hr} gives the results. The time-varying effect models assume proportional hazards for the covariates other than ER, so they give the same hazard ratio for both profiles.

\begin{figure*}[!t]
\centering
\includegraphics[width=\textwidth]{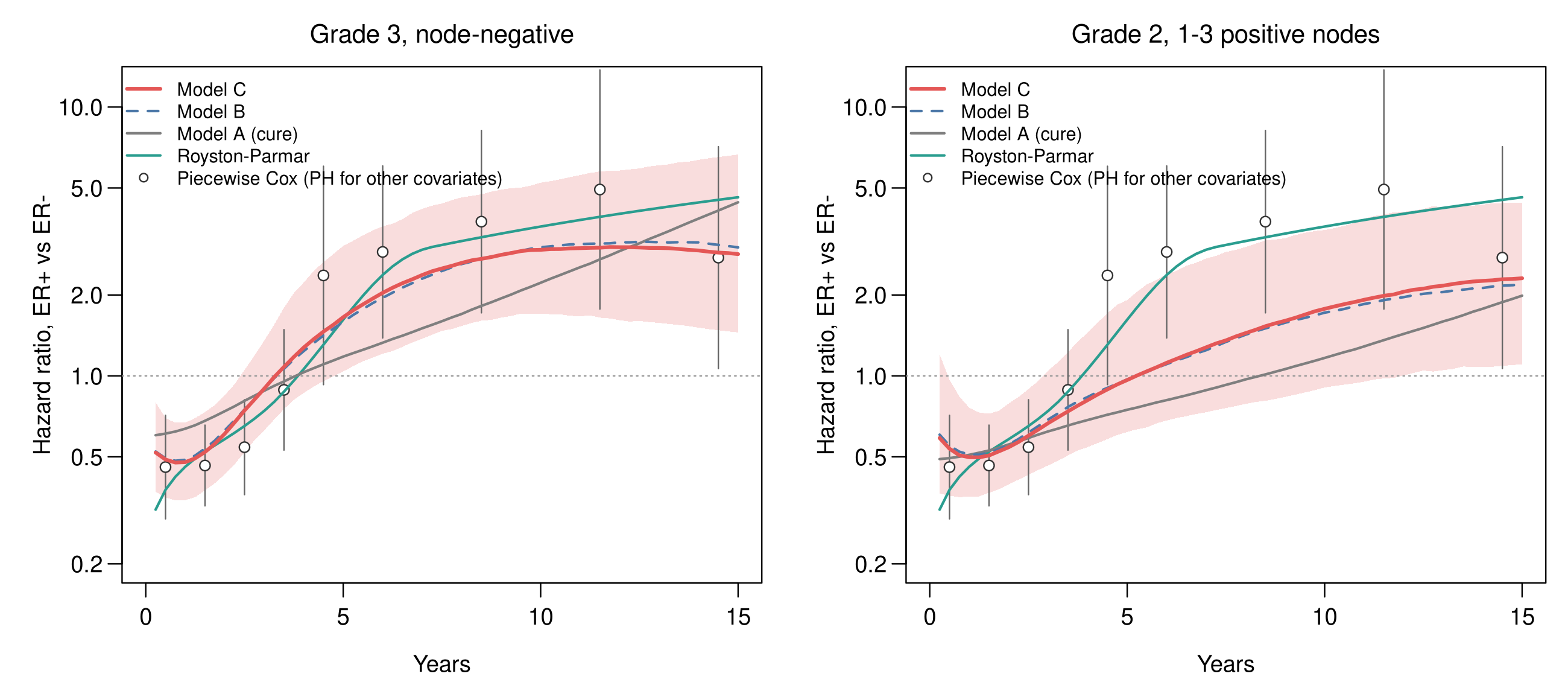}
\caption{METABRIC, adjusted analysis: hazard ratio of ER-positive versus ER-negative patients for profile~1 (left) and profile~2 (right). The band is the 95\% credible interval of model~C. The points and bars are piecewise Cox estimates of the ER effect on finer intervals, with proportional hazards for the other covariates, and are the same in both panels. The vertical axis is on the log scale.\label{fig:supp-hr}}
\end{figure*}

Figure~\ref{fig:supp-hr} shows the same results as curves, with one panel for each profile. The lines are the estimates of models A, B and C and of the Royston--Parmar model, the band is the 95\% credible interval of model~C, and the points are piecewise Cox estimates on short intervals. The Royston--Parmar curve and the piecewise Cox points are the same in both panels, because these methods assume proportional hazards for the covariates other than ER. Under models B and C the hazard ratio depends on the profile. For profile~1 their curves follow the piecewise Cox points, while for profile~2 they rise more slowly and lie below the points after about 5 years. This difference is expected, because the points assume that the hazard ratio is the same for every profile.

Under model~C the hazard ratio for profile~1 rises from 0.48 at 1 year to 2.94 at 10 years and stays near 3 (Table~\ref{tab:supp-hr}). For comparison, the lower part of Table~\ref{tab:supp-hr} repeats the hazard ratio of the main analysis without adjustment. The two are not the same quantity. The unadjusted hazard ratio compares all ER-positive with all ER-negative patients, whereas the adjusted one compares patients with the same values of the other covariates. Under model~C they are similar after about 5 years, with 1.65 against 1.49 at 5 years, 2.94 against 2.88 at 10 years and 2.84 against 2.59 at 15 years. In the first year the adjusted hazard ratio is closer to one, 0.48 against 0.30. For profile~2 the hazard ratio rises more slowly, from 0.50 at 1 year to 1.78 at 10 years and 2.31 at 15 years. In profile~2 the high-risk patients relapse more slowly, so it takes longer before nearly all high-risk ER-negative patients have relapsed, and the reversal is weaker. The cure models again show a hazard ratio that keeps rising, to 4.42 (model~A) and 7.63 (smcure) at 15 years for profile~1. For ER-negative patients with profile~1, the residual hazard under model~C was 0.007 per year (0.002 to 0.013) at 10 years, and the share of the hazard from the low-risk component was 0.79 (0.18 to 1.00; Table~\ref{tab:supp-decomp}).

\begin{table*}%
\caption{METABRIC, adjusted analysis: hazard ratio of ER-positive versus ER-negative patients at 1, 5, 10 and 15 years for two covariate profiles (age 60, HER2-negative, 25\,mm). Posterior median and 95\% credible interval for models A, B and C, and estimate with 95\% confidence interval for the other methods (point estimate only for smcure). The lower part repeats the hazard ratio of the main analysis without adjustment for comparison.\label{tab:supp-hr}}
\begin{adjustbox}{max width=\textwidth,max totalheight=0.85\textheight,center}
\begin{tabular}{@{}lllll@{}}\toprule
\textbf{Method} & \textbf{1 year} & \textbf{5 years} & \textbf{10 years} & \textbf{15 years} \\
\midrule
\multicolumn{5}{@{}l}{\textit{Profile 1, grade 3, node-negative}} \\
A & 0.64 [0.48, 0.81] & 1.18 [0.87, 1.66] & 2.22 [1.42, 3.97] & 4.42 [2.27, 10.53] \\
B & 0.49 [0.37, 0.66] & 1.59 [1.02, 2.74] & 3.01 [1.77, 5.39] & 3.01 [1.51, 6.96] \\
C & 0.48 [0.35, 0.67] & 1.65 [1.04, 3.04] & 2.94 [1.70, 5.23] & 2.84 [1.45, 6.66] \\
smcure & 0.70 & 1.46 & 3.26 & 7.63 \\
RP & 0.46 [0.35, 0.61] & 1.62 [1.09, 2.41] & 3.59 [2.31, 5.59] & 4.62 [2.58, 8.27] \\
Piecewise Cox & 0.46 [0.35, 0.61] & 0.79 [0.58, 1.07] & 4.13 [1.99, 8.57] & 3.13 [1.49, 6.60] \\
Cox, $\log t$ & 0.48 [0.37, 0.62] & 1.41 [1.12, 1.78] & 2.26 [1.65, 3.09] & 2.96 [2.04, 4.30] \\
\midrule
\multicolumn{5}{@{}l}{\textit{Profile 2, grade 2, 1--3 positive nodes}} \\
A & 0.51 [0.38, 0.67] & 0.75 [0.53, 1.12] & 1.17 [0.72, 2.17] & 1.99 [0.95, 4.98] \\
B & 0.51 [0.37, 0.78] & 0.97 [0.62, 1.86] & 1.72 [0.89, 3.59] & 2.19 [1.05, 4.86] \\
C & 0.50 [0.36, 0.76] & 0.97 [0.62, 1.91] & 1.78 [0.91, 3.49] & 2.31 [1.10, 4.41] \\
smcure & 0.50 & 0.71 & 1.11 & 1.92 \\
RP & 0.46 [0.35, 0.61] & 1.62 [1.09, 2.41] & 3.59 [2.31, 5.59] & 4.62 [2.58, 8.27] \\
Piecewise Cox & 0.46 [0.35, 0.61] & 0.79 [0.58, 1.07] & 4.13 [1.99, 8.57] & 3.13 [1.49, 6.60] \\
Cox, $\log t$ & 0.48 [0.37, 0.62] & 1.41 [1.12, 1.78] & 2.26 [1.65, 3.09] & 2.96 [2.04, 4.30] \\
\midrule
\multicolumn{5}{@{}l}{\textit{Main analysis without adjustment, ER only (Table~6 of the paper)}} \\
A & 0.38 [0.31, 0.47] & 0.95 [0.77, 1.20] & 2.42 [1.66, 3.76] & 6.46 [3.50, 13.05] \\
B & 0.30 [0.24, 0.39] & 1.45 [1.06, 2.15] & 2.79 [1.87, 4.58] & 2.60 [1.57, 4.61] \\
C & 0.30 [0.23, 0.38] & 1.49 [1.03, 2.20] & 2.88 [1.83, 4.52] & 2.59 [1.60, 4.65] \\
smcure & 0.39 & 0.93 & 2.48 & 6.76 \\
RP & 0.34 [0.26, 0.44] & 1.32 [0.89, 1.96] & 2.71 [1.76, 4.17] & 3.28 [1.86, 5.81] \\
Piecewise Cox & 0.34 [0.26, 0.44] & 0.63 [0.48, 0.85] & 3.07 [1.49, 6.32] & 2.35 [1.12, 4.92] \\
Cox, $\log t$ & 0.36 [0.28, 0.46] & 1.10 [0.89, 1.35] & 1.78 [1.32, 2.39] & 2.35 [1.64, 3.38] \\
\bottomrule
\end{tabular}
\end{adjustbox}
\end{table*}

\section{Sensitivity analyses}\label{supp:sens}

Table~\ref{tab:supp-sens} gives the ER results under the alternative settings described in Section~4.1, for the analysis with ER as the only covariate. In METABRIC we changed the prior for $\alpha$, the smoothing parameter $\tau_2$ and the number of knots of the low-risk baseline, and fitted model~B for comparison. In both cohorts we also fitted models B and C with $\beta_2 = 0$ for ER, using a $N(0, 0.01^2)$ prior. The within-component effect $\beta_1$, the hazard ratio at 10 years, the residual hazard of ER-negative patients and its share $\pi_2(10)$ change little across settings. The coefficient $\gamma$ changes more, and its interval excludes zero only under $\beta_2 = 0$ (in Rotterdam) or in the adjusted model with $\beta_2 = 0$ (in METABRIC, $\gamma = 0.69$, 95\% interval 0.13 to 1.39). The LPML differs by less than 1.5 between the fits with and without the restriction.

\begin{table*}%
\caption{Sensitivity analyses for ER (ER as the only covariate). All fits use four chains of 2,000 burn-in and 2,000 retained iterations, so the main-setting rows differ slightly from Table~6 of the paper. Posterior median and 95\% credible interval of $\gamma$ and $\beta_1$ for ER, the hazard ratio at 10 years, and the residual hazard $h_2(10)$ (per year) and share $\pi_2(10)$ of ER-negative patients.\label{tab:supp-sens}}
\begin{adjustbox}{max width=\textwidth,max totalheight=0.85\textheight,center}
\begin{tabular}{@{}llllll@{}}\toprule
\textbf{Setting} & $\gamma_{\rm ER}$ & $\beta_{1,\rm ER}$ & $\mathrm{HR}(10)$ & $h_2(10)$ & $\pi_2(10)$ \\
\midrule
\multicolumn{6}{@{}l}{\textit{METABRIC}} \\
Model C, main settings & -0.12 [-1.28, 1.72] & -1.38 [-1.90, -0.77] & 2.88 [1.85, 4.63] & 0.010 [0.006, 0.016] & 0.90 [0.52, 0.99] \\
$\alpha \sim N(0, 10^2)$ & -0.24 [-1.73, 1.38] & -1.26 [-1.99, -0.79] & 2.78 [1.90, 4.41] & 0.011 [0.005, 0.017] & 0.94 [0.55, 1.00] \\
$\alpha \sim$ Logistic$(0, 1)$ & -0.55 [-1.68, 0.91] & -1.25 [-1.86, -0.63] & 2.77 [1.82, 4.66] & 0.011 [0.006, 0.017] & 0.92 [0.55, 1.00] \\
$\tau_2 = 1$ & -0.26 [-2.23, 1.49] & -1.34 [-1.99, -0.11] & 2.90 [1.84, 5.13] & 0.010 [0.005, 0.017] & 0.88 [0.50, 1.00] \\
3 knots for the low-risk baseline & -0.40 [-1.58, 0.92] & -1.27 [-1.75, -0.77] & 2.92 [1.95, 4.82] & 0.010 [0.006, 0.016] & 0.92 [0.62, 1.00] \\
Model B & -0.31 [-1.65, 1.02] & -1.41 [-2.03, -0.65] & 2.82 [1.83, 4.34] & 0.010 [0.006, 0.017] & 0.87 [0.58, 1.00] \\
Model C, $\beta_2 = 0$ & 0.25 [-0.38, 1.56] & -1.49 [-2.08, -1.14] & 2.68 [1.69, 4.24] & 0.011 [0.006, 0.017] & 0.91 [0.62, 0.99] \\
Model B, $\beta_2 = 0$ & 0.22 [-0.35, 1.34] & -1.62 [-2.11, -1.21] & 2.58 [1.74, 4.09] & 0.011 [0.006, 0.018] & 0.89 [0.54, 0.99] \\
\midrule
\multicolumn{6}{@{}l}{\textit{Rotterdam}} \\
Model C, main settings & 0.97 [-0.19, 2.45] & -1.10 [-1.68, -0.71] & 1.98 [1.30, 3.16] & 0.025 [0.011, 0.040] & 0.90 [0.46, 0.99] \\
Model B & 0.89 [-0.34, 2.02] & -1.17 [-1.54, -0.70] & 2.04 [1.39, 3.19] & 0.025 [0.011, 0.037] & 0.88 [0.49, 0.99] \\
Model C, $\beta_2 = 0$ & 0.63 [0.07, 1.93] & -1.09 [-1.55, -0.76] & 1.91 [1.27, 3.07] & 0.028 [0.013, 0.042] & 0.93 [0.57, 1.00] \\
Model B, $\beta_2 = 0$ & 0.77 [0.03, 1.93] & -1.18 [-1.56, -0.83] & 1.96 [1.24, 3.01] & 0.026 [0.012, 0.041] & 0.89 [0.55, 0.99] \\
\bottomrule
\end{tabular}
\end{adjustbox}
\end{table*}

\section{Exploratory analysis of ER by tumor grade}\label{supp:grade}

Because the hazard ratio for ER under the mixture models depends on the other covariates, the adjusted model implies a hazard ratio for ER that differs by tumor grade, although it contains no interaction between ER and grade. We examined this in both cohorts, comparing the adjusted model~C with piecewise Cox models fitted separately within each grade. The analysis is exploratory, because ER-negative patients with grade~2 tumors are few.

\begin{figure*}[!t]
\centering
\includegraphics[width=\textwidth]{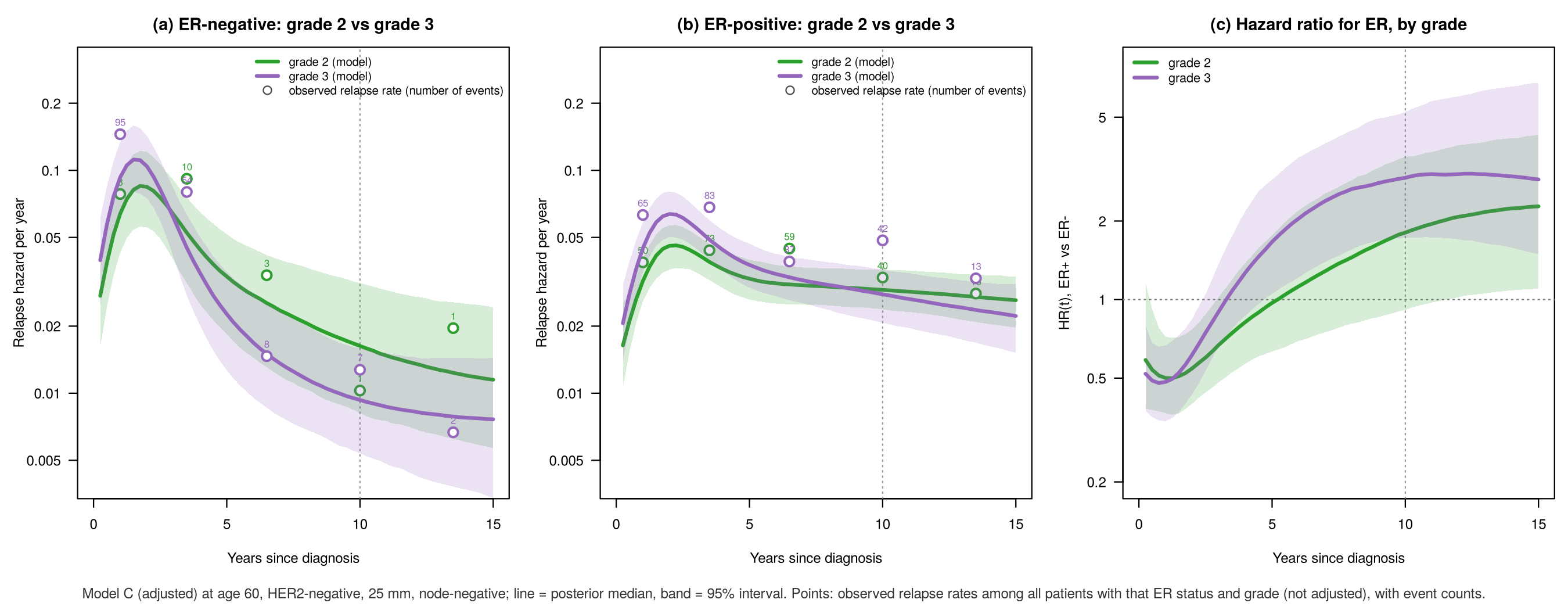}
\caption{METABRIC, adjusted model~C: relapse hazard by ER status for grade~2 and grade~3 (panels a and b) and the hazard ratio for ER by grade (panel c), for a patient aged 60 with a HER2-negative, 25\,mm, node-negative tumor. Points are observed relapse rates among all patients with the given ER status and grade, with the number of events.\label{fig:supp-grade-mb}}
\end{figure*}

In METABRIC (Figure~\ref{fig:supp-grade-mb}), for a patient aged 60 with a HER2-negative, 25\,mm, node-negative tumor, model~C gives a hazard ratio for ER at 10 years of about 1.8 for grade~2 and 3.0 for grade~3. The late hazard of ER-negative patients is higher for grade~2 (0.016 against 0.009 per year at 10 years, ratio 1.72, 95\% interval 0.94 to 3.42), because high-risk patients with grade~2 tumors relapse more slowly, so more of them remain at risk at late times. Within-grade piecewise Cox models point in the same direction, with a hazard ratio for ER between 5 and 15 years of 1.72 (0.70 to 4.22) for grade~2 and 3.36 (2.00 to 5.65) for grade~3, but only 5 ER-negative patients with grade~2 tumors relapsed after 5 years.

\begin{figure*}[!t]
\centering
\includegraphics[width=\textwidth]{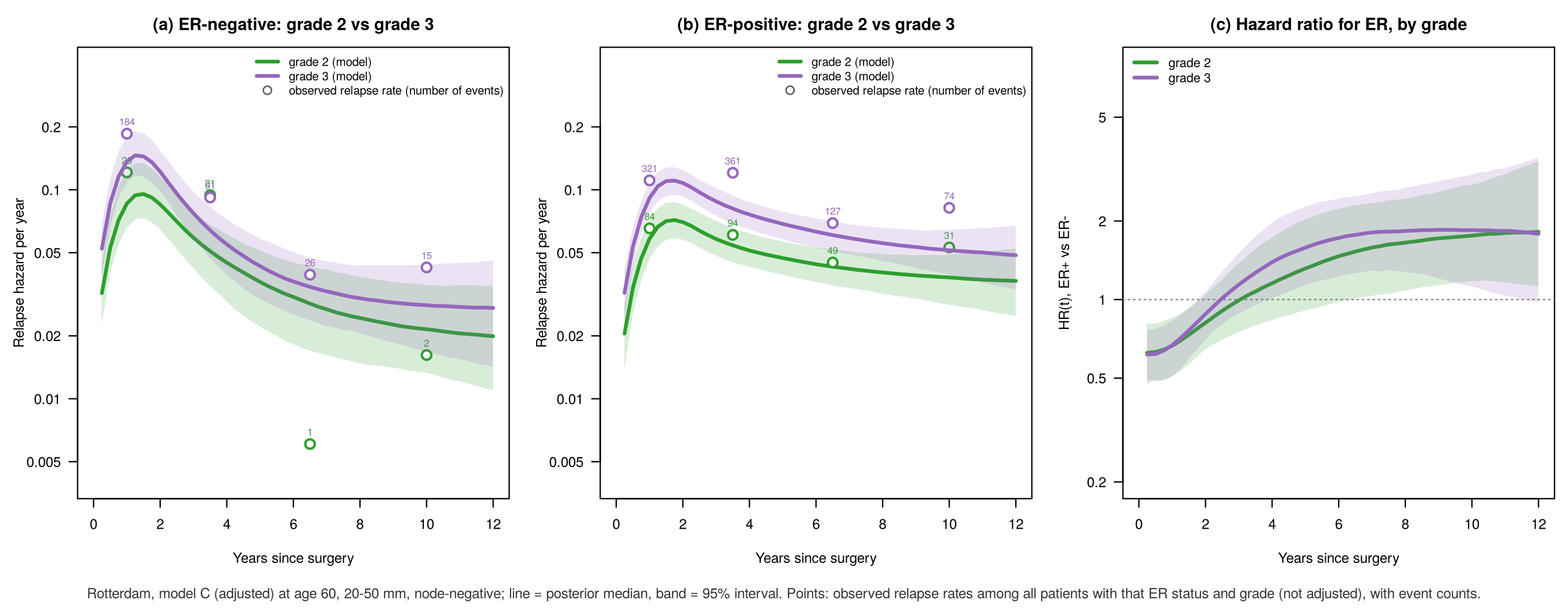}
\caption{Rotterdam, adjusted model~C: as Figure~\ref{fig:supp-grade-mb}, for a patient aged 60 with a 20--50\,mm, node-negative tumor.\label{fig:supp-grade-rt}}
\end{figure*}

In the Rotterdam cohort (Figure~\ref{fig:supp-grade-rt}), the adjusted model~C (age, grade, tumor size and nodes; HER2 is not available) gives almost the same hazard ratio for both grades (1.76 and 1.85 at 10 years). The within-grade piecewise Cox estimates for 5 to 12 years point the other way, 4.49 (1.42 to 14.2) for grade~2 and 1.81 (1.30 to 2.54) for grade~3, but again rest on only 3 relapses among ER-negative patients with grade~2 tumors. The pattern seen in METABRIC is therefore not replicated, and we do not draw conclusions about ER by grade.

\section{Additional figures for the Rotterdam cohort}\label{supp:rotterdam}

\begin{figure*}[!t]
\centering
\includegraphics[width=\textwidth]{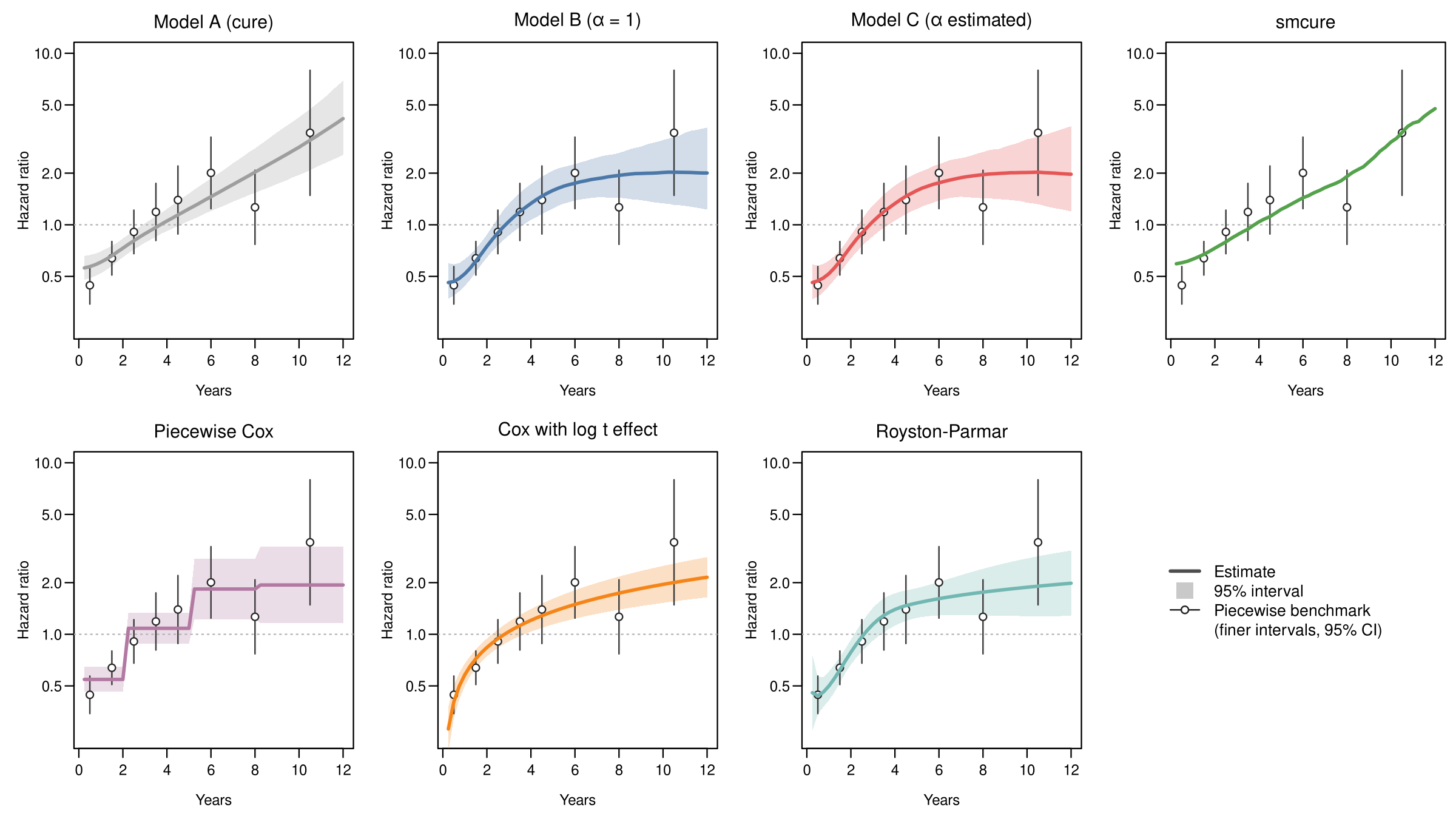}
\caption{Rotterdam: estimated hazard ratio for ER-positive versus ER-negative patients up to 12 years, presented as in Figure~4. The piecewise reference uses the intervals 0--1, 1--2, 2--3, 3--4, 4--5, 5--7, 7--9 and 9--12 years.\label{fig:supp-rt-hr}}
\end{figure*}

\begin{figure*}[!t]
\centering
\includegraphics[width=\textwidth]{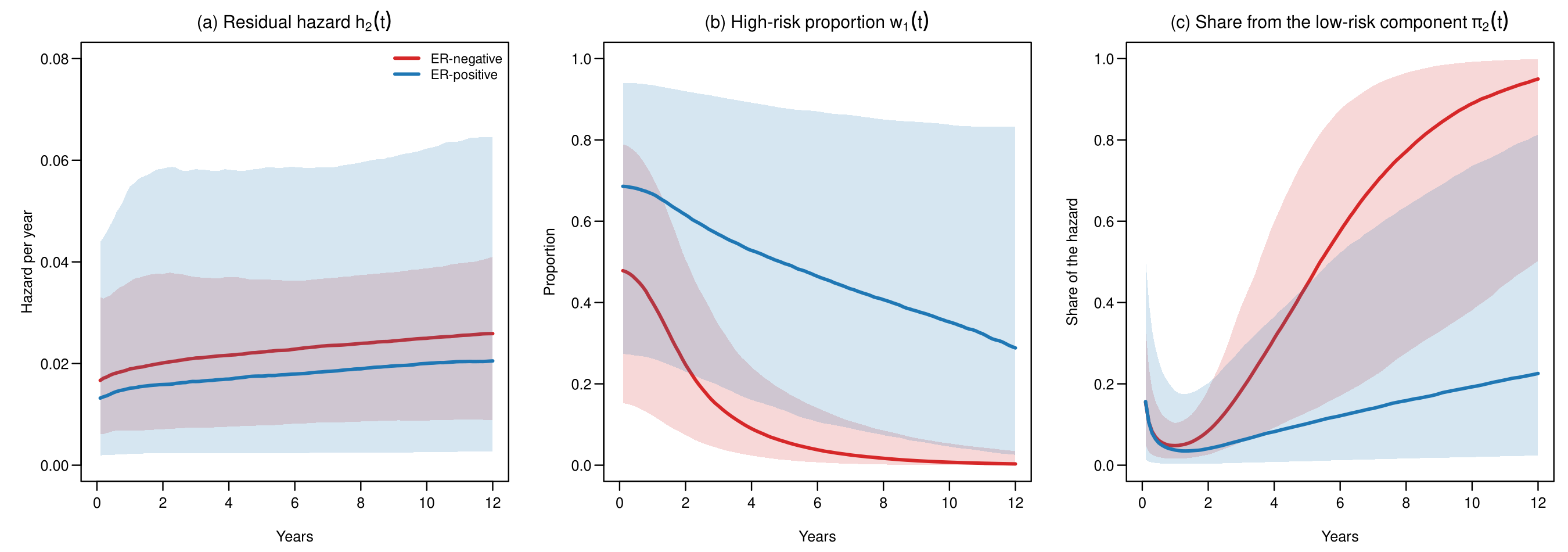}
\caption{Rotterdam, model~C: residual hazard $h_2(t)$, proportion $w_1(t)$ of high-risk patients among the patients still at risk, and share $\pi_2(t)$ of the hazard from the low-risk component, by ER status.\label{fig:supp-rt-decomp}}
\end{figure*}

Figures~\ref{fig:supp-rt-hr} and~\ref{fig:supp-rt-decomp} correspond to Figures~4 and~5 of the paper for the Rotterdam cohort, up to 12 years.

\clearpage
\section{Data summaries and decomposition for the applications}\label{supp:appdata}

This section gives the numbers behind the descriptions of the two cohorts in Section~4 of the paper. Table~\ref{tab:supp-cohort} summarizes the patients, events, follow-up, adjuvant treatment and Kaplan--Meier estimates by ER status. Table~\ref{tab:supp-rates} gives the observed relapse rates, that is, the number of events in an interval divided by the total follow-up time in that interval, and the numbers of patients at risk. Table~\ref{tab:supp-pw} gives the piecewise Cox hazard ratios for ER that are shown as reference points in Figure~4 of the paper and in Figure~\ref{fig:supp-rt-hr}. Table~\ref{tab:supp-decomp} gives the decomposition under model~C at 5 and 10 years, computed from the same 1,500 posterior draws as Figure~5 of the paper and Figure~\ref{fig:supp-rt-decomp}.

\begin{table*}%
\caption{Patients, events, adjuvant treatment and Kaplan--Meier estimates of the proportion without the event at 5, 10 and 15 years, by cohort and ER status. Median follow-up is estimated by the reverse Kaplan--Meier method. The event is relapse or death from breast cancer in METABRIC and relapse in Rotterdam.\label{tab:supp-cohort}}
\begin{adjustbox}{max width=\textwidth,max totalheight=0.85\textheight,center}
\begin{tabular}{@{}lrrrrrrr@{}}\toprule
 & & & \multicolumn{2}{c}{\textbf{Treatment}} & \multicolumn{3}{c}{\textbf{Kaplan--Meier}} \\
\cmidrule{4-5}\cmidrule{6-8}
\textbf{Group} & \textbf{Patients} & \textbf{Events} & \textbf{Endocrine} & \textbf{Chemotherapy} & \textbf{5 y} & \textbf{10 y} & \textbf{15 y} \\
\midrule
\multicolumn{8}{@{}l}{\textit{METABRIC} (median follow-up 12.8 years, longest 29.2 years)} \\
ER-negative & 431 & 194 & 29\% & 55\% & 0.60 & 0.56 & 0.53 \\
ER-positive & 1383 & 543 & 72\% & 11\% & 0.78 & 0.65 & 0.55 \\
\midrule
\multicolumn{8}{@{}l}{\textit{Rotterdam} (median follow-up 8.9 years, longest 19.3 years)} \\
ER-negative & 704 & 369 & 11\% & 19\% & 0.54 & 0.46 & 0.36 \\
ER-positive & 2278 & 1149 & 12\% & 19\% & 0.61 & 0.44 & 0.32 \\
\bottomrule
\end{tabular}
\end{adjustbox}
\end{table*}

\begin{table}%
\caption{Observed relapse rates per 100 person-years and numbers of events by interval of follow-up (years), by ER status, and numbers of patients at risk at selected times.\label{tab:supp-rates}}
\begin{adjustbox}{max width=\textwidth,max totalheight=0.85\textheight,center}
\begin{tabular}{@{}lrrrr@{}}\toprule
 & \multicolumn{2}{c}{\textbf{ER-negative}} & \multicolumn{2}{c}{\textbf{ER-positive}} \\
\cmidrule{2-3}\cmidrule{4-5}
\textbf{Interval} & \textbf{Rate} & \textbf{Events} & \textbf{Rate} & \textbf{Events} \\
\midrule
\multicolumn{5}{@{}l}{\textit{METABRIC}} \\
0--2 & 13.5 & 103 & 4.7 & 123 \\
2--5 & 8.1 & 64 & 5.1 & 168 \\
5--8 & 1.7 & 11 & 3.9 & 103 \\
8--12 & 1.2 & 8 & 3.8 & 90 \\
12--15 & 0.8 & 3 & 2.8 & 31 \\
15--20 & 1.7 & 5 & 2.2 & 21 \\
20--30 & 0.0 & 0 & 3.1 & 7 \\
\multicolumn{5}{@{}l}{Number at risk at 5, 10, 15, 20 years: ER-negative 237, 160, 98, 31; ER-positive 989, 595, 300, 106} \\
\midrule
\multicolumn{5}{@{}l}{\textit{Rotterdam}} \\
0--2 & 17.4 & 209 & 9.7 & 405 \\
2--5 & 9.2 & 112 & 10.0 & 455 \\
5--8 & 3.3 & 27 & 6.0 & 176 \\
8--12 & 3.6 & 17 & 7.1 & 105 \\
12--20 & 3.8 & 4 & 4.6 & 8 \\
\multicolumn{5}{@{}l}{Number at risk at 5, 10, 12, 15 years: ER-negative 336, 124, 56, 10; ER-positive 1235, 357, 115, 16} \\
\bottomrule
\end{tabular}
\end{adjustbox}
\end{table}

\begin{table}%
\caption{Piecewise Cox hazard ratio of ER-positive versus ER-negative patients on short intervals of follow-up (years), with 95\% confidence intervals. These are the reference points in Figure~4 of the paper (METABRIC) and in Figure~\ref{fig:supp-rt-hr} (Rotterdam).\label{tab:supp-pw}}
\begin{adjustbox}{max width=\textwidth,max totalheight=0.85\textheight,center}
\begin{tabular}{@{}lr@{}}\toprule
\textbf{Interval} & \textbf{Hazard ratio} \\
\midrule
\multicolumn{2}{@{}l}{\textit{METABRIC}} \\
0--1 & 0.32 [0.21, 0.50] \\
1--2 & 0.35 [0.25, 0.48] \\
2--3 & 0.43 [0.29, 0.64] \\
3--4 & 0.71 [0.43, 1.18] \\
4--5 & 1.89 [0.74, 4.78] \\
5--7 & 2.27 [1.09, 4.70] \\
7--10 & 2.82 [1.30, 6.11] \\
10--13 & 3.62 [1.31, 10.02] \\
13--16 & 2.00 [0.78, 5.13] \\
\midrule
\multicolumn{2}{@{}l}{\textit{Rotterdam}} \\
0--1 & 0.44 [0.34, 0.57] \\
1--2 & 0.64 [0.51, 0.80] \\
2--3 & 0.91 [0.68, 1.22] \\
3--4 & 1.19 [0.81, 1.74] \\
4--5 & 1.39 [0.88, 2.20] \\
5--7 & 2.01 [1.24, 3.24] \\
7--9 & 1.26 [0.77, 2.08] \\
9--12 & 3.44 [1.48, 7.96] \\
\bottomrule
\end{tabular}
\end{adjustbox}
\end{table}

\begin{table*}%
\caption{Decomposition under model~C at 5 and 10 years, by cohort and ER status. Posterior median and 95\% credible interval of the residual hazard $h_2(t)$, the proportion $w_1(t)$ of high-risk patients among the patients still at risk, and the share $\pi_2(t)$ of the hazard that comes from the low-risk component. The last block gives the same quantities for profile~1 of the METABRIC adjusted analysis (Section~\ref{supp:adjusted}), computed from 2,000 posterior draws.\label{tab:supp-decomp}}
\begin{adjustbox}{max width=\textwidth,max totalheight=0.85\textheight,center}
\begin{tabular}{@{}lllll@{}}\toprule
 & \multicolumn{2}{c}{\textbf{ER-negative}} & \multicolumn{2}{c}{\textbf{ER-positive}} \\
\cmidrule{2-3}\cmidrule{4-5}
\textbf{Quantity} & \textbf{5 years} & \textbf{10 years} & \textbf{5 years} & \textbf{10 years} \\
\midrule
\multicolumn{5}{@{}l}{\textit{METABRIC}} \\
Residual hazard $h_2(t)$, per year & 0.010 [0.005, 0.017] & 0.010 [0.005, 0.017] & 0.020 [0.005, 0.040] & 0.020 [0.005, 0.040] \\
Proportion $w_1(t)$ of high-risk patients & 0.05 [0.01, 0.14] & 0.00 [0.00, 0.03] & 0.31 [0.05, 0.88] & 0.20 [0.01, 0.85] \\
Share $\pi_2(t)$ of the hazard & 0.35 [0.15, 0.63] & 0.90 [0.55, 1.00] & 0.30 [0.02, 0.71] & 0.45 [0.04, 0.90] \\
\midrule
\multicolumn{5}{@{}l}{\textit{Rotterdam}} \\
Residual hazard $h_2(t)$, per year & 0.022 [0.008, 0.037] & 0.025 [0.009, 0.039] & 0.018 [0.002, 0.058] & 0.020 [0.003, 0.062] \\
Proportion $w_1(t)$ of high-risk patients & 0.06 [0.01, 0.18] & 0.01 [0.00, 0.05] & 0.50 [0.13, 0.88] & 0.35 [0.05, 0.84] \\
Share $\pi_2(t)$ of the hazard & 0.44 [0.13, 0.76] & 0.89 [0.38, 0.99] & 0.10 [0.01, 0.44] & 0.19 [0.02, 0.74] \\
\midrule
\multicolumn{5}{@{}l}{\textit{METABRIC, adjusted analysis, profile 1 (Section~S3.3)}} \\
Residual hazard $h_2(t)$, per year & 0.006 [0.002, 0.013] & 0.007 [0.002, 0.013] & 0.011 [0.001, 0.025] & 0.012 [0.001, 0.026] \\
Proportion $w_1(t)$ of high-risk patients & 0.04 [0.01, 0.13] & 0.00 [0.00, 0.04] & 0.23 [0.06, 0.53] & 0.13 [0.01, 0.42] \\
Share $\pi_2(t)$ of the hazard & 0.27 [0.06, 0.75] & 0.79 [0.18, 1.00] & 0.22 [0.02, 0.64] & 0.38 [0.03, 0.93] \\
\bottomrule
\end{tabular}
\end{adjustbox}
\end{table*}

\end{document}